\documentclass[superscriptaddress,amsmath,amssymb,
aps,prl,longbibliography,twocolumn]{revtex4-2}

\usepackage{mathrsfs}
\usepackage{amssymb}
\usepackage{amsmath}
\usepackage{graphicx}
\usepackage{subfigure}
\usepackage{dcolumn}
\usepackage{url}
\usepackage{color}
\usepackage{paralist}
\usepackage{soul}
\usepackage[T1]{fontenc}

\usepackage[dvipsnames]{xcolor}
\usepackage[colorlinks=true,
            linkcolor=red,
            urlcolor=blue,
            citecolor=blue]{hyperref}

\newcommand{\sgn}{\mathrm{sgn}}

\begin{document}


\title{Phase separation transition beyond mean-field  in a quasi-BEC and Tonks-Girardeau gas mixture in 1D}  

\author{Wen-Bin He}
 \email{wenbinqm@126.com} 
 \affiliation{School of Mathematics and Physics, Jinggangshan University, Ji’an 343009,  China }
\affiliation{Quantum Systems Unit, Okinawa Institute of Science and Technology Graduate University, 904-0495 Okinawa, Japan}%

\author{Yongping Zhang}
\affiliation{Institute for Quantum Science and Technology, Department of Physics, Shanghai University, Shanghai 200444, China}

\author{Thomas Busch}%
\email{thomas.busch@oist.jp}
\affiliation{Quantum Systems Unit, Okinawa Institute of Science and Technology Graduate University, 904-0495 Okinawa, Japan}%

\date{\today}

\begin{abstract}
We study the miscible–immiscible transition in a one-dimensional mixture of a quasi-Bose–Einstein condensate and a strongly correlated Tonks–Girardeau gas with repulsive interspecies interactions. Ground-state numerical calculations reveal repulsion-driven separation of the two density profiles. We find a partial breakdown of mean-field theory: quantum fluctuations in the TG gas shift the critical coupling away from the mean-field prediction, whereas the spatial extent of the gas mixture after the transition remains well described by a mean-field approximation. A jump in the derivative of the ground-state energy with respect to the interspecies coupling indicates a first-order transition. Using the density overlap as an order parameter, we map the phase diagram and show that the critical coupling depends on the particle density, unlike in standard binary BEC mixtures. These effects should be accessible in modern ultracold-atom experiments.
\end{abstract}

\maketitle

\section{Introduction}
Quantum mixtures have recently attracted considerable attention because of their rich physical properties, including phase separation (PS) \cite{hotl,hanpu,Aop,Minguzzi_Tosi,yixx_suncp,garcia2014quantum,zqyu,Renyuan}, self-bound quantum droplets (QDs) \cite{Semeghini,Cabrera,huliu}, and emergent excitation modes \cite{chin_vs}. A familiar classical example of phase separation is a mixture of water and oil. In the quantum realm, binary Bose-Einstein condensate (BEC) mixtures provide a prototypical system in which phase separation can be observed, and the criterion for PS can be expressed as $g_{AB}^{2}>g_{A}g_{B}$ \cite{Aop,Petrov,Miguelreview,aksu2021,Abid,Xundapra}, where $g_A$ and $g_B$ are the intraspecies repulsion strengths and $g_{AB}$ is the interspecies repulsion strength. For binary BEC mixtures, the critical point for PS is independent of particle density and can be accurately determined using mean-field theory. The fraction of the system length $L$ occupied by species A is given by $L_A/L=1/(1+\sqrt{g_BN_B^2/g_AN_A^2})$ \cite{Miguelreview}, where $N_A$ and $N_B$ are the particle numbers of species A and B, respectively. Phase separation in binary BEC mixtures has been observed experimentally \cite{Sinatra,Matthew}. More recently, phase separation in quantum mixtures has emerged as a central theme of ultracold-atom research. Normal-superfluid phase separation in spin-half bosons \cite{zqyu} and phase separation induced by spin-orbit coupling \cite{Yongping} have both been actively explored, underscoring the growing role of phase separation as a unifying concept across diverse quantum-mixture settings.

Since particles in binary BEC mixtures in free space predominantly occupy the zero-momentum state, their mean-field interaction energy, which is quadratic in the density, plays a dominant role in the phase-separation transition. However, when the kinetic energy of a quantum gas cannot be ignored, the above criterion for PS may no longer apply. An example of this is a one-dimensional mixture of a quasi-Bose-Einstein condensate and a Tonks-Girardeau (TG) gas, where the kinetic-energy density of the TG gas scales cubically with the particle density. This different energy scaling and the strongly correlated character of the TG gas raise the question of whether a BEC-TG mixture undergoes a miscible–immiscible transition. If it does, how does the critical point depend on parameters such as the interaction strengths and particle densities? What order parameter characterizes the PS transition, and what is the phase diagram of the BEC-TG mixture?

In this work, we address these questions by studying the miscibility of a BEC-TG gas mixture. Recently, T.~Keller et al.~\cite{timkeller} identified a self-pinning state in such a system. In a companion work, we investigated the attractive-interaction regime of the same mixture, where kinetic-energy-stabilized quantum droplets emerge \cite{qd_wenbin}. Minimizing the energy functional of the mixture yields a coupled nonlinear Schr\"{o}dinger equation and an eigenvalue equation. Our ground-state calculations show that, as the interspecies repulsion increases, the BEC density becomes concentrated near the center, while the TG gas is depleted from that region. This separation of the density profiles is fast and signals a phase-separation transition. The derivative of the ground-state energy with respect to the interspecies coupling $g_\text{int}$ also exhibits a jump at the critical point, which appears at a point different to the mean-field prediction. We also determine the spatial extent of the BEC numerically and using an analytical mean-field approximation. Finally, we use density overlap as an order parameter to map out the phase diagram of the BEC-TG mixture. Because both BECs and TG gases can be realized in ultracold-atom experiments, this transition may be experimentally observable.

\begin{figure*}[t]
\centering
\subfigure{ \includegraphics[width=1\linewidth]
{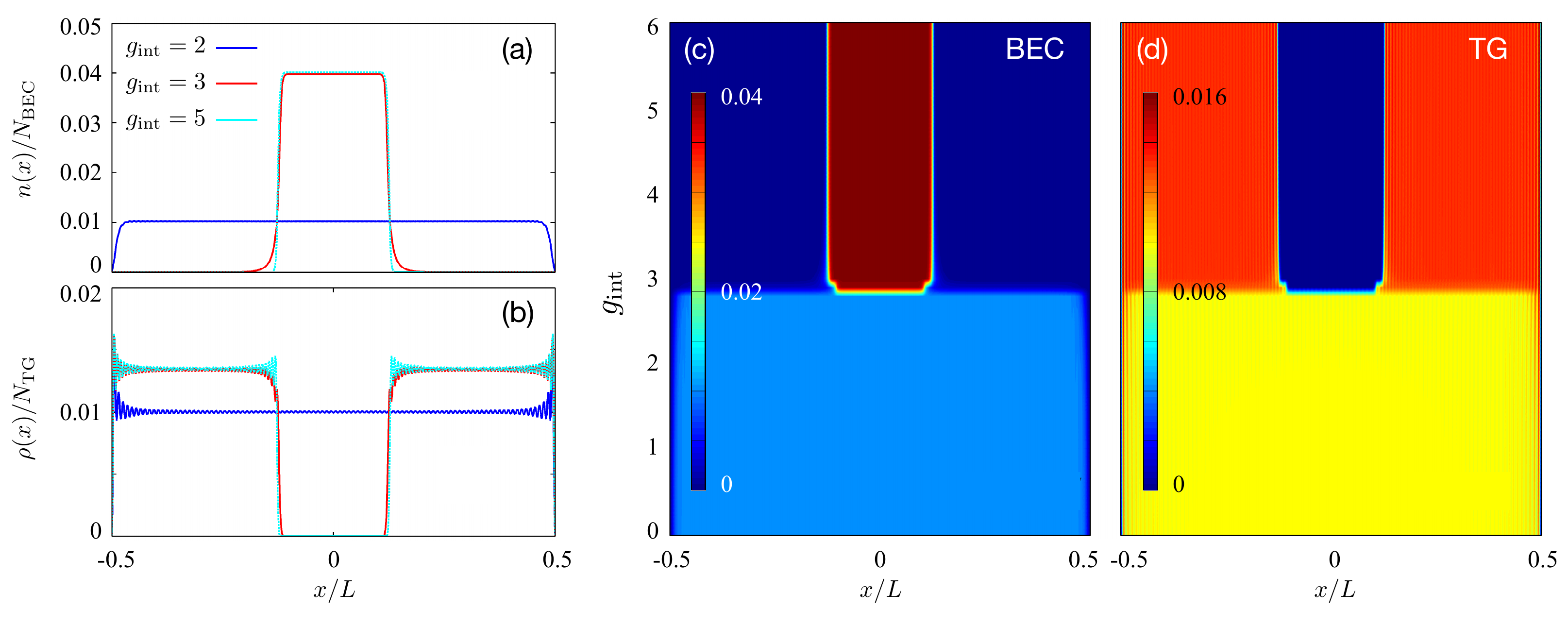}
}
\caption{ Normalized density profiles of (a) the BEC and (b) the TG gas for selected values of the interspecies repulsion $g_{\mathrm{int}}$. Contour plots of the normalized densities of (c) the BEC and (d) the TG gas as a function of  $g_{\mathrm{int}}$. Parameters: $L=N_{\mathrm{TG}}=N_{\mathrm{BEC}}=100$ and $g_{\mathrm{BEC}}=1$. }
\label{fig_tgbec_nbec100ntg100L100}
\end{figure*}

\section{Model}

In ultracold-atom experiments, strong transverse trapping can confine the dynamics of a quantum gas to an effectively one-dimensional geometry~\cite{Bloch}. Here we consider a bosonic gas prepared in two hyperfine states, with one component in the strongly correlated regime and the other in the weakly correlated regime. Producing such a BEC-TG gas mixture can be done using a component-selective Feshbach resonance \cite{feshbach}. We describe the BEC by a mean-field wave function $\psi(x)$ and the $N=N_{\text{TG}}$ TG particles by the Girardeau wave function
$\Phi(x_1,\ldots,x_N)=\prod_{i<j}\sgn(x_i-x_j)\det_{m,n}[\phi_m(x_n)]/\sqrt{N!}$,
where ${\phi_n(x)}{n=1}^{N}$ are single-particle orbitals. The coupled stationary equations of motion follow from minimizing the energy functional of the mixture
\begin{align}
E(\psi,&\phi_n)=\int dx \left( \psi^{*}(x) \left[-\frac{1}{2}\frac{\partial^2}{\partial x^2}+\frac{1}{2}g_{\text{BEC}}|\psi|^2\right]\psi(x)
+ \right. \nonumber \\
&+\left. \sum_{n=1}^{N}\phi_n^{*}(x)\left[-\frac{1}{2}\frac{\partial^2}{\partial x^2}\phi_n(x)\right]+g_{\text{int}}|\psi(x)|^2\rho(x) \right),
\label{eq_E}
\end{align}
and are given by 
\begin{align}
&\left(-\frac{1}{2}\frac{\partial^2}{\partial x^2}+g_{\text{int}}\rho(x)+g_{\text{BEC}}|\psi|^2\right)\psi(x)=\mu\psi(x), \label{eq_bec} \\
&\left(-\frac{1}{2}\frac{\partial^2}{\partial x^2}+g_{\text{int}}|\psi(x)|^2\right)\phi_n(x)=\epsilon_n\phi_n(x).
\label{eq_tg}
\end{align}
The BEC density $n(x)=|\psi(x)|^2$ and TG density $\rho(x)=\sum_{n=1}^{N_{\text{TG}}}|\phi_n(x)|^2$ satisfy the normalization conditions
\begin{eqnarray}
\int dx|\psi(x)|^2=N_{\text{BEC}}, \qquad \int dx\rho(x)=N_{\text{TG}}.
\end{eqnarray}
We obtain the ground state in a box of length $L$ and define the mean densities $n_{\text{BEC}}=N_{\text{BEC}}/L$ and $n_{\text{TG}}=N_{\text{TG}}/L$. The interspecies coupling $g_{\text{int}}$ and BEC intraspecies coupling $g_{\text{BEC}}$ are finite and repulsive, while the TG gas corresponds to the limit of infinite intraspecies repulsion, $g_B\to\infty$. We assume equal masses, $m_{\text{BEC}}=m_{\text{TG}}=m$; unequal masses can be accommodated by modifying the kinetic-energy coefficients. We set $\hbar^2/m=1$ and use the energy density $\epsilon=E/L$ in the analysis below. The ground state of Eqs.~\eqref{eq_bec} and \eqref{eq_tg} is obtained through imaginary-time evolution for the BEC wave function and iterative solution of the TG single-particle eigenvalue equations. Through the Bose-Fermi mapping \cite{Girardeau}, these equations also describe the corresponding one-dimensional Bose-Fermi mixture with a noninteracting fermionic component \cite{Imambekov,Decamp_2017,Siegl,Bishal,Kunal,imambekov_exact,Rakshit}. This connection is relevant to the experimental setup of Ref.~\cite{chin_vs} and the theoretical model of Ref.~\cite{Wuzg}.

\section{ Beyond mean-field phase separation}

The miscibility of a quantum mixture is governed by competing tendencies: kinetic energy and intraspecies repulsion favor spatial extension, whereas interspecies repulsion favors reduced density overlap. When the kinetic energy or the intraspecies repulsion dominates, the components can lower their ground-state energy by occupying more extended regions. In a two-component system, sufficiently strong interspecies repulsion instead favors separating the components to minimize their overlap. For binary BEC mixtures, the phase-separation criterion $g_{AB}^{2}>g_Ag_B$ can be derived within mean-field theory. In a BEC–TG mixture, strong quantum fluctuations of the TG gas make the transition more complex. We therefore solve Eqs.~\eqref{eq_bec} and \eqref{eq_tg} numerically to explore the phase-separation transition.

Figures~\ref{fig_tgbec_nbec100ntg100L100}(a) and (b) show the normalized density distributions of the BEC and TG gases for three different values of the interspecies repulsion strength.  Figures~\ref{fig_tgbec_nbec100ntg100L100}(c) and (d) show the corresponding density distributions as the repulsion is varied from zero to $g_{\text{int}}=6$.  For a relatively weak interspecies repulsion, such as $g_{\text{int}}=2$ (blue lines), the BEC is distributed nearly uniformly throughout the box, while the TG gas exhibits small density fluctuations around its mean value.  As $g_{\text{int}}$ increases, the BEC becomes concentrated in the central region, approximately $x\in(-12,12)$, whereas the TG gas is expelled from this region and occupies the remaining space. Beyond $g_\text{int}\approx 3$ the two gases form clear density interfaces, indicating a miscible–immiscible phase transition.  Compared with a binary BEC mixture at the same density and intraspecies interaction strength, the BEC–TG mixture has a larger critical coupling, and the BEC occupies a smaller spatial region (see Fig.~\ref{fig_tgbec_nbec100ntg100L100}).   Therefore, the phase-separation criterion for a binary BEC mixture no longer applies to the BEC–TG mixture.   We also note that the density distributions of the BEC–TG mixture remain parity symmetric and form two interfaces. In contrast to the single-interface density distribution found in one-dimensional binary BEC mixtures \cite{Xunda}, we argue that the absence of a nonlinear intraspecies interaction term for the TG gas makes it difficult for the BEC–TG mixture to spontaneously break parity symmetry during phase separation \cite{Filatrella,Wangliang,Mistakidis,Rianne}.

\textit{Mean-field analysis.}
We use a mean-field approach to provide a theoretical understanding of the phase transition described above. We assume that the two components are uniformly distributed when interacting only weakly, and hence the kinetic energy of the BEC can be neglected. Only the BEC intraspecies interaction energy, the kinetic energy of the TG gas with ignorable tiny interaction in realistic experiment, and the interspecies interaction energy are retained. The ground-state energy of the BEC–TG mixture before phase separation is then
\begin{equation}
E_{0}=\frac{g_{\text{BEC}}N^{2}_{\text{BEC}}}{2L}
+\frac{\pi^{2}N^{3}_{\text{TG}}}{6L^2}
+g_{\text{int}}\frac{N_{\text{BEC}}N_{\text{TG}}}{L}.
\label{E_MF_gcl}
\end{equation}
We introduce the ground-state energy density $\epsilon=E_{0}/L$, which depends only on the mean densities $n_{\text{BEC}}$ and $n_{\text{TG}}$. According to the stability criterion for the energy surface, the uniform mixture is locally stable when the determinant of the Hessian matrix of the energy density is positive
\begin{equation}
D(n_{\text{BEC}},n_{\text{TG}})
=\det\left[\frac{\partial^2\epsilon}{\partial n_i\partial n_j}\right]>0,
\end{equation}
where the indices $i,j$ label the BEC and TG components. We obtain
\begin{equation}
D(n_{\text{BEC}},n_{\text{TG}})
=\pi^2g_{\text{BEC}}n_{\text{TG}}-g_{\text{int}}^2>0.
\end{equation}
Thus, the uniform mixture is locally stable if
\begin{equation}
\pi\sqrt{g_{\text{BEC}}n_{\text{TG}}}>g_{\text{int}}.
\label{mf_gc}
\end{equation}
When this condition is violated, the uniform mixture becomes unstable toward a miscible–immiscible transition at the mean-field level \cite{Kunal,Salasnich}.

After phase separation, the two components occupy separate spatial regions of lengths $L_{\text{BEC}}$ and $L_{\text{TG}}$. Assuming negligible density overlap, the interspecies interaction no longer contributes to the ground-state energy. Within the mean-field approximation, the energy is then
\begin{equation}
E_{0}=\frac{g_{\text{BEC}}N^{2}_{\text{BEC}}}{2L_{\text{BEC}}}
+\frac{\pi^{2}N^{3}_{\text{TG}}}{6L_{\text{TG}}^2}.
\label{E_MF_gcr}
\end{equation}
The equilibrium values of $L_{\text{BEC}}$ and $L_{\text{TG}}$ minimize $E_0$ subject to the constraint $L_{\text{BEC}}+L_{\text{TG}}=L$. This gives
\begin{equation}
\frac{\partial E_{0}}{\partial L_{\text{BEC}}}
=0
=-\frac{g_{\text{BEC}}N^{2}_{\text{BEC}}}{2L_{\text{BEC}}^{2}}
+\frac{\pi^{2}N^{3}_{\text{TG}}}{3L_{\text{TG}}^3},
\end{equation}
which is equivalent to the condition of a pressure equilibrium between the two components. After some algebra, we obtain a cubic equation that determines their occupation lengths after the phase separation
\begin{equation}
\nu^{3}-g^{\prime}\nu-g^{\prime}=0,
\label{eq_cubic}
\end{equation}
where
\begin{equation}
\nu=\frac{L}{L_{\text{BEC}}}-1
=\frac{L_{\text{TG}}}{L_{\text{BEC}}},
\qquad
g^{\prime}
=\frac{2\pi^{2}N^{3}_{\text{TG}}}
{3g_{\text{BEC}}N^{2}_{\text{BEC}}L}>0.
\end{equation}
This cubic equation has one positive root, while the other two roots are either both negative or form a complex-conjugate pair, as shown in Fig.~\ref{MF_nu_root} of the Supplemental Material. Only the positive root is physically relevant. Once this root is obtained, the occupation length of the BEC component can be found as
\begin{equation}
L_{\text{BEC}}=\frac{L}{1+\nu}.
\end{equation}
The ground-state energies of the uniform and phase-separated configurations can be used to determine the critical coupling, while the minimization of the phase-separated energy determines the occupation lengths of the two components. By reducing the density overlap between the BEC and TG gas, the mixture lowers its energy and undergoes a miscible–immiscible transition. In the following, we compare these mean-field predictions with our numerical results.

\begin{figure}[tb!]
\centering
\includegraphics[width=\linewidth]{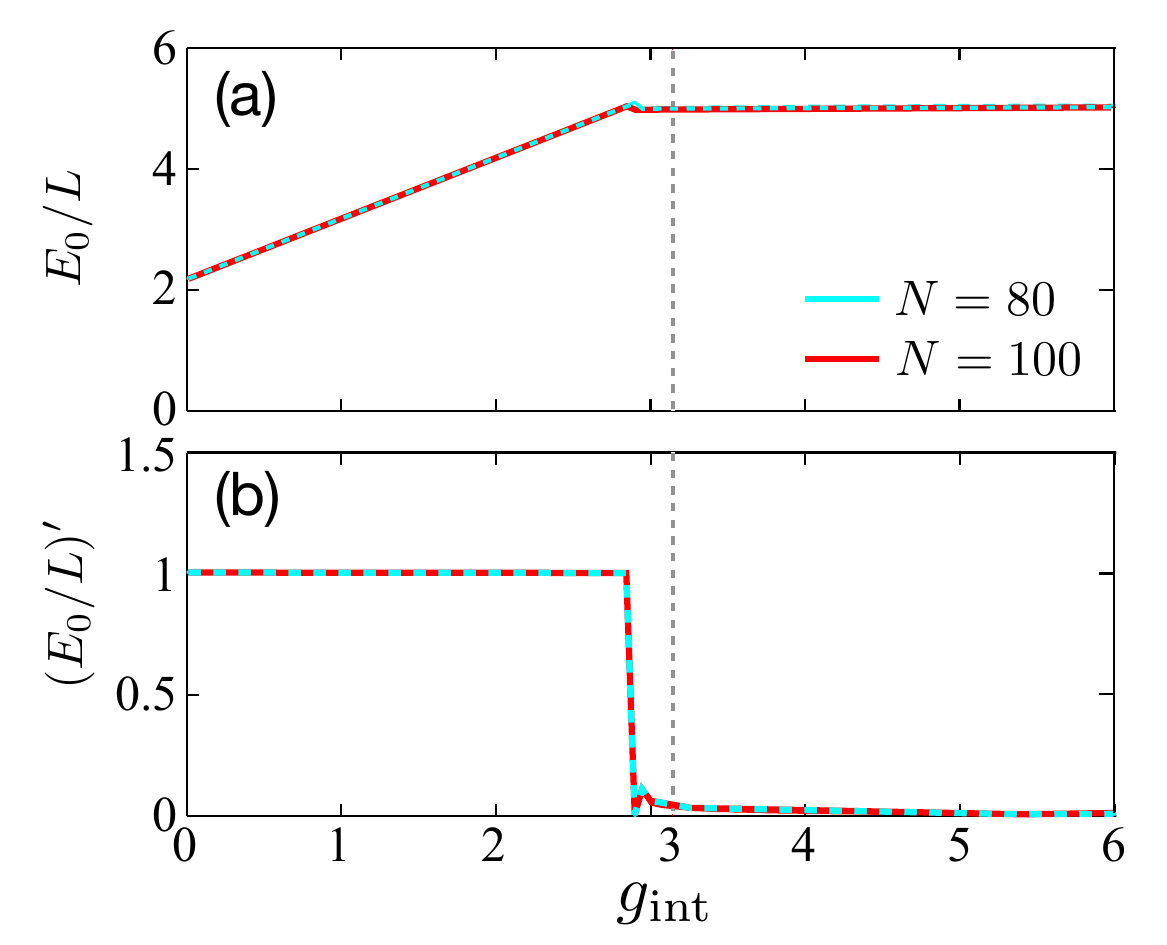}
\caption{  
(a) Ground-state energy density and (b) its derivative with respect to the interspecies coupling $g_{\text{int}}$. Results are shown for $L=N_{\text{TG}}=N_{\text{BEC}}=80$ and $100$, with $g_{\text{BEC}}=1$. The numerical critical coupling for phase separation is $g_c\sim2.9$. The red dashed line indicates the mean-field prediction, $g_{\mathrm{mf}}=\pi$.
} 
\label{tgbec_LN_E0_diff}
\end{figure}

The phase-separation transition can also be identified from the energy and its derivative with respect to the coupling parameter $g_{\mathrm{int}}$. Figure~\ref{tgbec_LN_E0_diff} shows the total energy density in panel (a) and its first derivative in panel (b) for two system sizes, $N=[80,100]$. One can immediately see that the curves for both sizes essentially collapse onto a single curve. Similarly, Fig.~\ref{tgbec_Nall} of the Supplemental Material shows the density distributions of the BEC and TG gas as functions of the interspecies repulsion for $N=[50,60,70,80,90]$, at fixed density. The results are nearly identical for all system sizes. After an appropriate rescaling, the density distributions near the miscible–immiscible transition are scale invariant and self-similar~\cite{Goldenfeld}. These observations suggest that the phase-separation transition persists in the thermodynamic limit.

In Fig.~\ref{tgbec_LN_E0_diff}(b), the first derivative of the energy remains nearly constant before the transition and then abruptly drops to zero, strongly indicating a first-order phase transition. This derivative is given by $\partial E/\partial g_{\mathrm{int}}=\int dx|\psi(x)|^2\rho(x)$ and therefore represents the density overlap between the BEC and the TG gas. Its discontinuous change reveals the underlying nature of the miscible–immiscible transition: the density overlap between the two components changes abruptly as the system undergoes a first-order phase transition.

\begin{figure}[t!]
\centering
\subfigure{ \includegraphics[width=1.05\linewidth]
{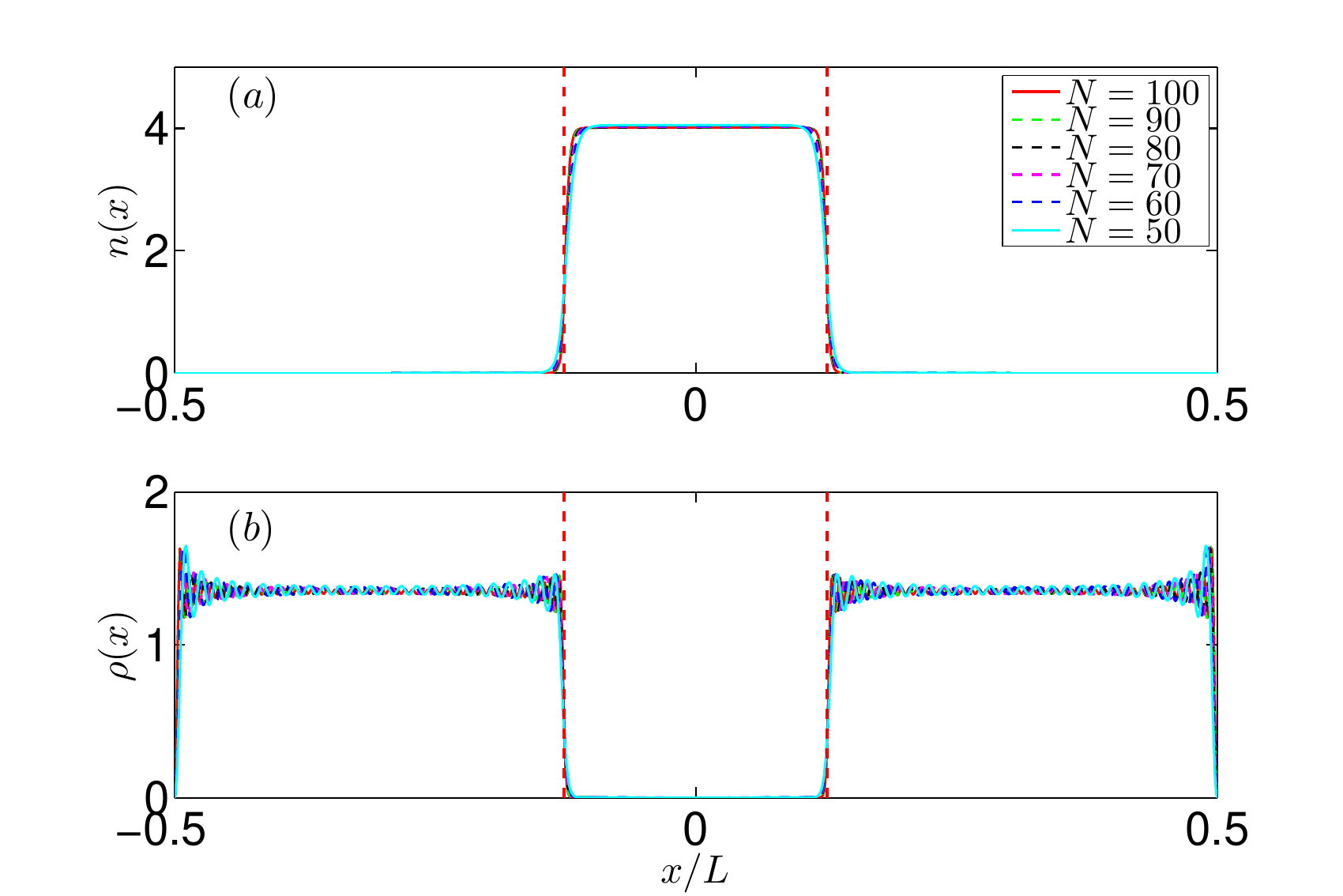}
}
\caption{The density distribution of BEC (a) and TG gas (b) at repulsion $g_{\text{int}}=5$ vary with normalized coordinate $x/L$ for different  particle number $L=N_{\text{TG}}=N_{\text{BEC}}=N,g_{\text{BEC}}=1$. Red dash line are the results of occupation length of mean field method.}  
\label{fig_tgbec_gbec1_nx_NL}
\end{figure}

For the parameters used in Fig.~\ref{tgbec_LN_E0_diff}, the physical root of Eq.~(\ref{eq_cubic}) is $\nu \simeq 2.96$. The mean-field approach therefore predicts a critical interaction strength $g_\text{mf}=\pi$ and a BEC occupation length $L_{\text{BEC}}\simeq 0.2525L$. These mean-field predictions are indicated by the grey dashed lines in Fig.~\ref{tgbec_LN_E0_diff} and in the plot of the BEC occupation length in Fig.~\ref{fig_tgbec_gbec1_nx_NL} by the red dashed lines. By contrast, the nonanalyticity in the derivative of the numerically calculated ground-state energy yields a critical interaction strength of $g_c\simeq 2.9$, which is smaller than the mean-field prediction. This discrepancy demonstrates that the critical point of the phase-separation transition in the quasi-BEC–TG mixture is not fully captured by the mean-field description.

To examine the density distributions in the phase-separated regime and compare them with the mean-field predictions, Fig.~\ref{fig_tgbec_gbec1_nx_NL} shows the density profiles for $N=50,60,70,80,90$ and $100$, with the density of both gases fixed to unity. The curves for the different particle numbers nearly collapse onto a single curve, demonstrating that the density profiles depend only weakly on the system size. Moreover, the BEC occupation length predicted by Eq.~(\ref{eq_cubic}) within the mean-field approach, indicated by the red dashed line in Fig.~\ref{fig_tgbec_gbec1_nx_NL}, agrees closely with the exact numerical results obtained from Eqs.~(\ref{eq_bec}) and~(\ref{eq_tg}).

Small Friedel oscillations are visible in the density profile of the TG gas, which arise from the open boundary conditions. Although the mean-field approach accurately predicts the BEC occupation length in the phase-separated regime, it does not accurately capture the critical point of the transition. Quantum fluctuations cause the TG-gas density to deviate from the uniform distribution assumed in the mean-field treatment. Consequently, when the two components overlap, the mean-field approximation does not fully describe their interaction energy, leading to a discrepancy between the mean-field and exact critical points. After phase separation, however, the interspecies contribution to the ground-state energy becomes negligible. The occupation length obtained by minimizing the mean-field energy therefore agrees well with the exact numerical result in this regime.

\begin{figure}[t]
\centering
\subfigure{ \includegraphics[width=\linewidth] 
{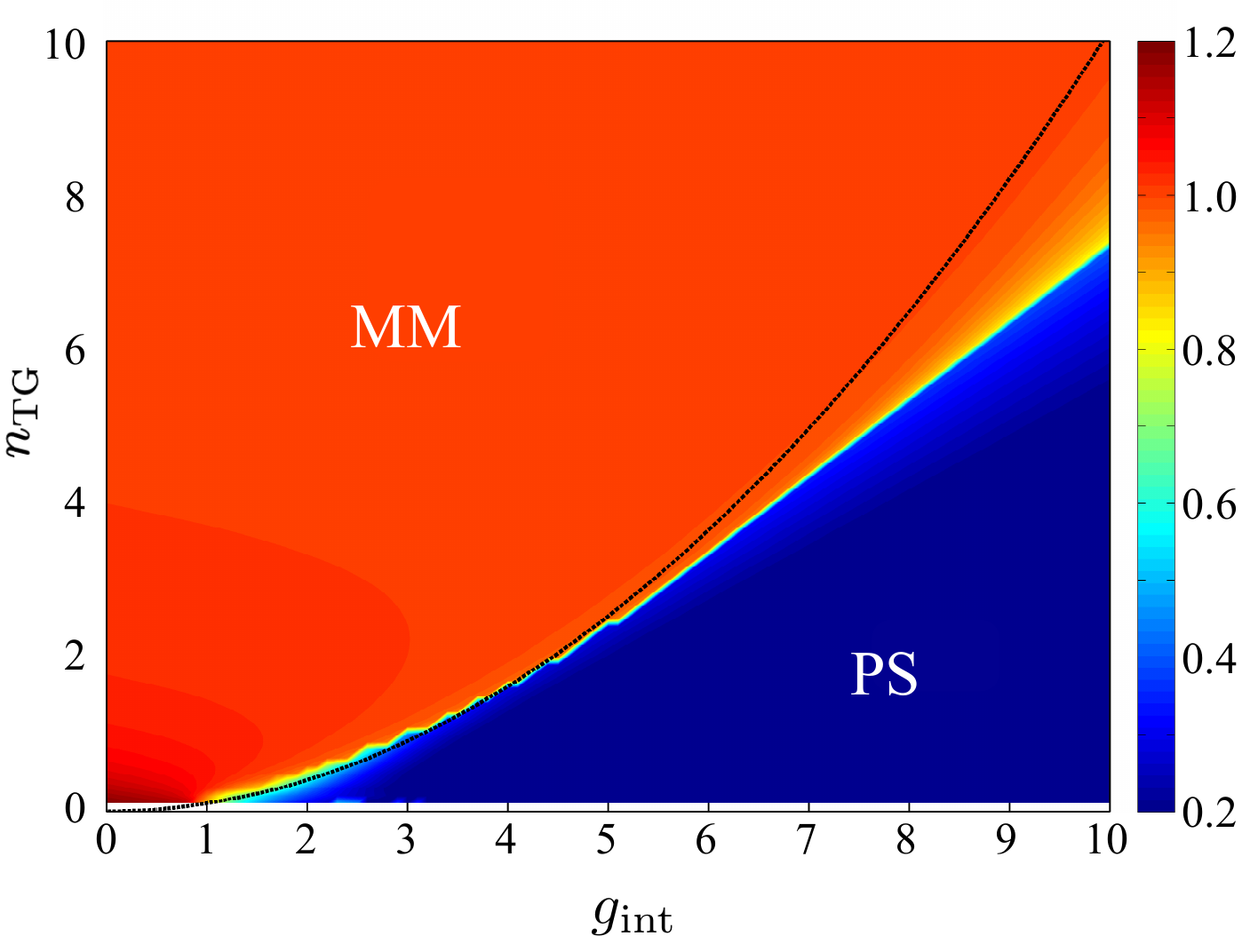}}
\caption{Phase diagram determined from the density-overlap order parameter. The diagram shows two distinct phases: the miscible-mixture (MM) phase and the phase-separated (PS) phase. The black dashed line indicates the phase boundary predicted by the mean-field approximation. } 
\label{fig_tgbec_L10_gbec1_PD_ntg}
\end{figure}

In contrast to binary BEC mixtures, the critical point for phase separation in a BEC–TG mixture depends on the density. As can be seen from Eq.~\eqref{E_MF_gcl}, the kinetic energy scales differently with density from the intra- and interspecies interaction energies. In particular, the kinetic energy of the TG gas cannot be neglected. Because the phase-separation transition results from the competition between the kinetic energy and the interspecies repulsion, its critical point is naturally density dependent.

The non-negligible kinetic energy also requires the wave functions to remain sufficiently smooth to allow for a second order derivative, resulting in nonuniform density profiles that cannot be captured by a simple mean-field treatment based on uniform densities. The miscible–immiscible transition in the BEC–TG mixture therefore extends beyond this mean-field description. In the following, we determine the phase diagram of the BEC–TG mixture.

{\it Order parameter.} Determining the phase diagram is essential for characterizing a system that undergoes a phase transition, as it provides direct insight into the state of the system throughout the relevant parameter space. We refer to the phases before and after the transition as the miscible-mixture (MM) and phase-separated (PS) phases, respectively. The energy and density distributions discussed above can be used to identify the transition, but they are not convenient quantities for distinguishing the MM and PS phases across the full parameter space. Since the miscible–immiscible transition is governed by the suppression of the density overlap between the two bosonic components, an appropriate order parameter should directly quantify this overlap. We therefore introduce the dimensionless order parameter
\begin{equation}
\mathcal{O}
=
\frac{\int \rho(x)n(x)\,dx}
{n_{\text{BEC}}n_{\text{TG}}L}
=
\frac{L\int \rho(x)n(x)\,dx}
{\int \rho(x)\,dx\int n(x)\,dx},
\label{op_denscov}
\end{equation}
which represents the normalized density overlap between the BEC and TG gas, as discussed further in the Appendix. By the Hellmann–Feynman theorem, this quantity is also the appropriately normalized first derivative of the energy with respect to the transition-driving parameter $g_{\text{int}}$. Before phase separation, the two components have nearly uniform, overlapping density distributions, and hence $\mathcal{O}$ is close to unity. As phase separation occurs and the density overlap is suppressed, $\mathcal{O}$ decreases toward zero.

Figure~\ref{fig_tgbec_L10_gbec1_PD_ntg} shows the order parameter as a function of the interspecies repulsion $g_{\text{int}}$ and the TG-gas density. The red region corresponds to the miscible-mixture phase, in which the density overlap is large, whereas the blue region represents the phase-separated phase, in which the overlap is strongly suppressed. A clear boundary separates the two phases, demonstrating that the quantity defined in Eq.~(\ref{op_denscov}) provides a suitable order parameter for characterizing the phase-separation transition in the BEC–TG mixture.

The black dashed line in Fig.~\ref{fig_tgbec_L10_gbec1_PD_ntg} indicates the mean-field phase boundary obtained from Eq.~(\ref{mf_gc}). At low TG-gas densities, the mean-field prediction is close to the exact numerical phase boundary. As the density increases, however, the discrepancy between the two boundaries becomes increasingly pronounced. The small oscillations visible along the numerical phase boundary arise from finite-size effects. In the limit of very low TG-gas density, $n_{\text{TG}}\ll 1$, corresponding to a strongly density-imbalanced BEC–TG mixture~\cite{tim_scipost}, the phase boundary becomes less sharply defined. Moreover, within the small region where $n_{\text{TG}}\ll n_{\text{BEC}}$, we predict that the system passes through an intriguing partially miscible bubble state before becoming fully immiscible.

The present model has the same mean-field critical point as the one-dimensional Bose–Fermi mixture considered in Refs.~\cite{Kunal,imambekov_exact}. However, as demonstrated by Figs.~\ref{fig_tgbec_nbec100ntg100L100} and~\ref{tgbec_LN_E0_diff}, as well as Fig.~\ref{tgbec_Nall} of the Supplemental Material, the critical point is not accurately captured by the mean-field approximation. Consequently, the mean-field phase diagram reported in Ref.~\cite{Kunal} is expected to be qualitatively informative but quantitatively inaccurate. Indeed, the phase boundary obtained from the density-overlap order parameter in Fig.~\ref{fig_tgbec_L10_gbec1_PD_ntg} consistently differs from the mean-field prediction.

This discrepancy originates from the strongly correlated nature of the TG gas, which cannot be described accurately at the mean-field level. In the Tonks–Girardeau limit, the infinite repulsion prevents two particles from occupying the same position, producing correlations that strongly affect both the energy and the density profile. Mean-field approximations can therefore only be applied with particular caution to low-dimensional quantum systems such as one-dimensional BEC–TG and BEC–Fermi mixtures. A quantitatively reliable phase boundary requires the TG or Fermi component to be treated beyond mean field, as in the calculations underlying Fig.~\ref{fig_tgbec_L10_gbec1_PD_ntg}.

We conclude that a miscible–immiscible phase transition occurs in a one-dimensional BEC–TG mixture. As demonstrated by the phase diagram in Fig.~\ref{fig_tgbec_L10_gbec1_PD_ntg}, this transition provides an example of phase separation that is not quantitatively captured by a mean-field description, in contrast to the behavior of binary BEC mixtures. The kinetic energy of the TG gas remains significant and imposes smoothness constraints on its wave function, leading to a nonuniform density distribution. The interplay between this kinetic-energy contribution and the interspecies repulsion gives rise to the distinctive miscible–immiscible transition of the BEC–TG mixture. As discussed in the Supplemental Material, calculations starting from symmetric and asymmetric initial conditions converge to the same critical point in the thermodynamic limit, while their ground-state energies differ only slightly for finite systems.

{\it Conclusion.} We have determined the ground state of a one-dimensional BEC–TG mixture and identified a phase-separation mechanism characterized by a sharp kink in the density profiles. Our numerical and mean-field analyses show that the derivative of the ground-state energy with respect to the interspecies interaction strength $g_{\text{int}}$ changes discontinuously at the phase-separation point, indicating its first-order character. However, the critical interaction strength differs appreciably from the mean-field prediction, demonstrating the importance of beyond-mean-field effects. We have also determined the BEC occupation length both numerically and analytically. Finally, by introducing the normalized density overlap as an order parameter, we have mapped out the phase diagram of the BEC–TG mixture.

BECs and TG gases can both be realized in ultracold-atom experiments, making the predicted beyond-mean-field phase-separation transition potentially accessible to experimental observation. As future directions, we plan to investigate sound propagation in BEC–TG mixtures, motivated by related studies of three-dimensional Bose–Fermi mixtures~\cite{chin_vs,Wuzg}, and to explore properties of quantum droplets in these systems~\cite{Semeghini,huliu,Petrov,exp_Ferioli,qd_wenbin}.

\section{acknowledgments}
We thank Dr.~S.~I.~Mistakidis for helpful discussions. This work was supported by the Okinawa Institute of Science and Technology Graduate University (OIST) and used the computing resources provided by the Scientific Computing and Data Analysis Section of the Research Support Division at OIST. We also acknowledge support from the JST
Grant No.~JPMJPF2221. YZ is also supported by the National Natural Science Foundation of China (NSFC) under Grants No. 12374247 and No. 11974235, as well as by the Shanghai Municipal Science and Technology Major Project (Grant No. 2019SHZDZX01-ZX04).  WBH is supported by JZB2619.

\bibliography{tgbecbib}%

\begin{thebibliography}{42}%
\makeatletter
\providecommand \@ifxundefined [1]{%
 \@ifx{#1\undefined}
}%
\providecommand \@ifnum [1]{%
 \ifnum #1\expandafter \@firstoftwo
 \else \expandafter \@secondoftwo
 \fi
}%
\providecommand \@ifx [1]{%
 \ifx #1\expandafter \@firstoftwo
 \else \expandafter \@secondoftwo
 \fi
}%
\providecommand \natexlab [1]{#1}%
\providecommand \enquote  [1]{``#1''}%
\providecommand \bibnamefont  [1]{#1}%
\providecommand \bibfnamefont [1]{#1}%
\providecommand \citenamefont [1]{#1}%
\providecommand \href@noop [0]{\@secondoftwo}%
\providecommand \href [0]{\begingroup \@sanitize@url \@href}%
\providecommand \@href[1]{\@@startlink{#1}\@@href}%
\providecommand \@@href[1]{\endgroup#1\@@endlink}%
\providecommand \@sanitize@url [0]{\catcode `\\12\catcode `\$12\catcode `\&12\catcode `\#12\catcode `\^12\catcode `\_12\catcode `\%12\relax}%
\providecommand \@@startlink[1]{}%
\providecommand \@@endlink[0]{}%
\providecommand \url  [0]{\begingroup\@sanitize@url \@url }%
\providecommand \@url [1]{\endgroup\@href {#1}{\urlprefix }}%
\providecommand \urlprefix  [0]{URL }%
\providecommand \Eprint [0]{\href }%
\providecommand \doibase [0]{https://doi.org/}%
\providecommand \selectlanguage [0]{\@gobble}%
\providecommand \bibinfo  [0]{\@secondoftwo}%
\providecommand \bibfield  [0]{\@secondoftwo}%
\providecommand \translation [1]{[#1]}%
\providecommand \BibitemOpen [0]{}%
\providecommand \bibitemStop [0]{}%
\providecommand \bibitemNoStop [0]{.\EOS\space}%
\providecommand \EOS [0]{\spacefactor3000\relax}%
\providecommand \BibitemShut  [1]{\csname bibitem#1\endcsname}%
\let\auto@bib@innerbib\@empty
\bibitem [{\citenamefont {Ho}\ and\ \citenamefont {Shenoy}(1996)}]{hotl}%
  \BibitemOpen
  \bibfield  {author} {\bibinfo {author} {\bibfnamefont {T.-L.}\ \bibnamefont {Ho}}\ and\ \bibinfo {author} {\bibfnamefont {V.~B.}\ \bibnamefont {Shenoy}},\ }\bibfield  {title} {\bibinfo {title} {{Binary Mixtures of Bose Condensates of Alkali Atoms}},\ }\href {https://doi.org/10.1103/PhysRevLett.77.3276} {\bibfield  {journal} {\bibinfo  {journal} {Phys. Rev. Lett.}\ }\textbf {\bibinfo {volume} {77}},\ \bibinfo {pages} {3276} (\bibinfo {year} {1996})}\BibitemShut {NoStop}%
\bibitem [{\citenamefont {Pu}\ and\ \citenamefont {Bigelow}(1998)}]{hanpu}%
  \BibitemOpen
  \bibfield  {author} {\bibinfo {author} {\bibfnamefont {H.}~\bibnamefont {Pu}}\ and\ \bibinfo {author} {\bibfnamefont {N.~P.}\ \bibnamefont {Bigelow}},\ }\bibfield  {title} {\bibinfo {title} {{Properties of Two-Species Bose Condensates}},\ }\href {https://doi.org/10.1103/PhysRevLett.80.1130} {\bibfield  {journal} {\bibinfo  {journal} {Phys. Rev. Lett.}\ }\textbf {\bibinfo {volume} {80}},\ \bibinfo {pages} {1130} (\bibinfo {year} {1998})}\BibitemShut {NoStop}%
\bibitem [{\citenamefont {Ao}\ and\ \citenamefont {Chui}(1998)}]{Aop}%
  \BibitemOpen
  \bibfield  {author} {\bibinfo {author} {\bibfnamefont {P.}~\bibnamefont {Ao}}\ and\ \bibinfo {author} {\bibfnamefont {S.~T.}\ \bibnamefont {Chui}},\ }\bibfield  {title} {\bibinfo {title} {{Binary Bose-Einstein condensate mixtures in weakly and strongly segregated phases}},\ }\href {https://doi.org/10.1103/PhysRevA.58.4836} {\bibfield  {journal} {\bibinfo  {journal} {Phys. Rev. A}\ }\textbf {\bibinfo {volume} {58}},\ \bibinfo {pages} {4836} (\bibinfo {year} {1998})}\BibitemShut {NoStop}%
\bibitem [{\citenamefont {Minguzzi}\ and\ \citenamefont {Tosi}(2000)}]{Minguzzi_Tosi}%
  \BibitemOpen
  \bibfield  {author} {\bibinfo {author} {\bibfnamefont {A.}~\bibnamefont {Minguzzi}}\ and\ \bibinfo {author} {\bibfnamefont {M.}~\bibnamefont {Tosi}},\ }\bibfield  {title} {\bibinfo {title} {{Schematic phase diagram and collective excitations in the collisional regime for trapped boson–fermion mixtures at zero temperature}},\ }\href {https://doi.org/https://doi.org/10.1016/S0375-9601(00)00154-7} {\bibfield  {journal} {\bibinfo  {journal} {Physics Letters A}\ }\textbf {\bibinfo {volume} {268}},\ \bibinfo {pages} {142} (\bibinfo {year} {2000})}\BibitemShut {NoStop}%
\bibitem [{\citenamefont {Yi}\ and\ \citenamefont {Sun}(2001)}]{yixx_suncp}%
  \BibitemOpen
  \bibfield  {author} {\bibinfo {author} {\bibfnamefont {X.~X.}\ \bibnamefont {Yi}}\ and\ \bibinfo {author} {\bibfnamefont {C.~P.}\ \bibnamefont {Sun}},\ }\bibfield  {title} {\bibinfo {title} {{Phase separation of a trapped Bose-Fermi gas mixture: Beyond the Thomas-Fermi approximation}},\ }\href {https://doi.org/10.1103/PhysRevA.64.043608} {\bibfield  {journal} {\bibinfo  {journal} {Phys. Rev. A}\ }\textbf {\bibinfo {volume} {64}},\ \bibinfo {pages} {043608} (\bibinfo {year} {2001})}\BibitemShut {NoStop}%
\bibitem [{\citenamefont {Garc{\'\i}a-March}\ \emph {et~al.}(2014)\citenamefont {Garc{\'\i}a-March}, \citenamefont {Juli{\'a}-D{\'\i}az}, \citenamefont {Astrakharchik}, \citenamefont {Busch}, \citenamefont {Boronat},\ and\ \citenamefont {Polls}}]{garcia2014quantum}%
  \BibitemOpen
  \bibfield  {author} {\bibinfo {author} {\bibfnamefont {M.~A.}\ \bibnamefont {Garc{\'\i}a-March}}, \bibinfo {author} {\bibfnamefont {B.}~\bibnamefont {Juli{\'a}-D{\'\i}az}}, \bibinfo {author} {\bibfnamefont {G.}~\bibnamefont {Astrakharchik}}, \bibinfo {author} {\bibfnamefont {T.}~\bibnamefont {Busch}}, \bibinfo {author} {\bibfnamefont {J.}~\bibnamefont {Boronat}},\ and\ \bibinfo {author} {\bibfnamefont {A.}~\bibnamefont {Polls}},\ }\bibfield  {title} {\bibinfo {title} {{Quantum correlations and spatial localization in one-dimensional ultracold bosonic mixtures}},\ }\href {https://iopscience.iop.org/article/10.1088/1367-2630/16/10/103004} {\bibfield  {journal} {\bibinfo  {journal} {New Journal of Physics}\ }\textbf {\bibinfo {volume} {16}},\ \bibinfo {pages} {103004} (\bibinfo {year} {2014})}\BibitemShut {NoStop}%
\bibitem [{\citenamefont {He}\ \emph {et~al.}(2020)\citenamefont {He}, \citenamefont {Gao},\ and\ \citenamefont {Yu}}]{zqyu}%
  \BibitemOpen
  \bibfield  {author} {\bibinfo {author} {\bibfnamefont {L.}~\bibnamefont {He}}, \bibinfo {author} {\bibfnamefont {P.}~\bibnamefont {Gao}},\ and\ \bibinfo {author} {\bibfnamefont {Z.-Q.}\ \bibnamefont {Yu}},\ }\bibfield  {title} {\bibinfo {title} {{Normal-Superfluid Phase Separation in Spin-Half Bosons at Finite Temperature}},\ }\href {https://doi.org/10.1103/PhysRevLett.125.055301} {\bibfield  {journal} {\bibinfo  {journal} {Phys. Rev. Lett.}\ }\textbf {\bibinfo {volume} {125}},\ \bibinfo {pages} {055301} (\bibinfo {year} {2020})}\BibitemShut {NoStop}%
\bibitem [{\citenamefont {Lin}\ \emph {et~al.}(2026)\citenamefont {Lin}, \citenamefont {Qin},\ and\ \citenamefont {Liao}}]{Renyuan}%
  \BibitemOpen
  \bibfield  {author} {\bibinfo {author} {\bibfnamefont {J.-Y.}\ \bibnamefont {Lin}}, \bibinfo {author} {\bibfnamefont {W.}~\bibnamefont {Qin}},\ and\ \bibinfo {author} {\bibfnamefont {R.}~\bibnamefont {Liao}},\ }\bibfield  {title} {\bibinfo {title} {{Phase transition, phase separation, and mode softening of a two-component Bose-Einstein condensate in an optical cavity}},\ }\href {https://doi.org/10.1103/qwdq-35pv} {\bibfield  {journal} {\bibinfo  {journal} {Phys. Rev. A}\ }\textbf {\bibinfo {volume} {113}},\ \bibinfo {pages} {013317} (\bibinfo {year} {2026})}\BibitemShut {NoStop}%
\bibitem [{\citenamefont {Semeghini}\ \emph {et~al.}(2018)\citenamefont {Semeghini}, \citenamefont {Ferioli}, \citenamefont {Masi}, \citenamefont {Mazzinghi}, \citenamefont {Wolswijk}, \citenamefont {Minardi}, \citenamefont {Modugno}, \citenamefont {Modugno}, \citenamefont {Inguscio},\ and\ \citenamefont {Fattori}}]{Semeghini}%
  \BibitemOpen
  \bibfield  {author} {\bibinfo {author} {\bibfnamefont {G.}~\bibnamefont {Semeghini}}, \bibinfo {author} {\bibfnamefont {G.}~\bibnamefont {Ferioli}}, \bibinfo {author} {\bibfnamefont {L.}~\bibnamefont {Masi}}, \bibinfo {author} {\bibfnamefont {C.}~\bibnamefont {Mazzinghi}}, \bibinfo {author} {\bibfnamefont {L.}~\bibnamefont {Wolswijk}}, \bibinfo {author} {\bibfnamefont {F.}~\bibnamefont {Minardi}}, \bibinfo {author} {\bibfnamefont {M.}~\bibnamefont {Modugno}}, \bibinfo {author} {\bibfnamefont {G.}~\bibnamefont {Modugno}}, \bibinfo {author} {\bibfnamefont {M.}~\bibnamefont {Inguscio}},\ and\ \bibinfo {author} {\bibfnamefont {M.}~\bibnamefont {Fattori}},\ }\bibfield  {title} {\bibinfo {title} {{Self-Bound Quantum Droplets of Atomic Mixtures in Free Space}},\ }\href {https://doi.org/10.1103/PhysRevLett.120.235301} {\bibfield  {journal} {\bibinfo  {journal} {Phys. Rev. Lett.}\ }\textbf {\bibinfo {volume} {120}},\ \bibinfo {pages} {235301} (\bibinfo {year} {2018})}\BibitemShut {NoStop}%
\bibitem [{\citenamefont {Cabrera}\ \emph {et~al.}(2018)\citenamefont {Cabrera}, \citenamefont {Tanzi}, \citenamefont {Sanz}, \citenamefont {Naylor}, \citenamefont {Thomas}, \citenamefont {Cheiney},\ and\ \citenamefont {Tarruell}}]{Cabrera}%
  \BibitemOpen
  \bibfield  {author} {\bibinfo {author} {\bibfnamefont {C.~R.}\ \bibnamefont {Cabrera}}, \bibinfo {author} {\bibfnamefont {L.}~\bibnamefont {Tanzi}}, \bibinfo {author} {\bibfnamefont {J.}~\bibnamefont {Sanz}}, \bibinfo {author} {\bibfnamefont {B.}~\bibnamefont {Naylor}}, \bibinfo {author} {\bibfnamefont {P.}~\bibnamefont {Thomas}}, \bibinfo {author} {\bibfnamefont {P.}~\bibnamefont {Cheiney}},\ and\ \bibinfo {author} {\bibfnamefont {L.}~\bibnamefont {Tarruell}},\ }\bibfield  {title} {\bibinfo {title} {{Quantum liquid droplets in a mixture of Bose-Einstein condensates}},\ }\href {https://doi.org/10.1126/science.aao5686} {\bibfield  {journal} {\bibinfo  {journal} {Science}\ }\textbf {\bibinfo {volume} {359}},\ \bibinfo {pages} {301} (\bibinfo {year} {2018})}\BibitemShut {NoStop}%
\bibitem [{\citenamefont {Hu}\ and\ \citenamefont {Liu}(2020)}]{huliu}%
  \BibitemOpen
  \bibfield  {author} {\bibinfo {author} {\bibfnamefont {H.}~\bibnamefont {Hu}}\ and\ \bibinfo {author} {\bibfnamefont {X.-J.}\ \bibnamefont {Liu}},\ }\bibfield  {title} {\bibinfo {title} {{Consistent Theory of Self-Bound Quantum Droplets with Bosonic Pairing}},\ }\href {https://doi.org/10.1103/PhysRevLett.125.195302} {\bibfield  {journal} {\bibinfo  {journal} {Phys. Rev. Lett.}\ }\textbf {\bibinfo {volume} {125}},\ \bibinfo {pages} {195302} (\bibinfo {year} {2020})}\BibitemShut {NoStop}%
\bibitem [{\citenamefont {Patel}\ \emph {et~al.}(2023)\citenamefont {Patel}, \citenamefont {Cai}, \citenamefont {Ando},\ and\ \citenamefont {Chin}}]{chin_vs}%
  \BibitemOpen
  \bibfield  {author} {\bibinfo {author} {\bibfnamefont {K.}~\bibnamefont {Patel}}, \bibinfo {author} {\bibfnamefont {G.}~\bibnamefont {Cai}}, \bibinfo {author} {\bibfnamefont {H.}~\bibnamefont {Ando}},\ and\ \bibinfo {author} {\bibfnamefont {C.}~\bibnamefont {Chin}},\ }\bibfield  {title} {\bibinfo {title} {{Sound Propagation in a Bose-Fermi Mixture: From Weak to Strong Interactions}},\ }\href {https://doi.org/10.1103/PhysRevLett.131.083003} {\bibfield  {journal} {\bibinfo  {journal} {Phys. Rev. Lett.}\ }\textbf {\bibinfo {volume} {131}},\ \bibinfo {pages} {083003} (\bibinfo {year} {2023})}\BibitemShut {NoStop}%
\bibitem [{\citenamefont {Petrov}(2015)}]{Petrov}%
  \BibitemOpen
  \bibfield  {author} {\bibinfo {author} {\bibfnamefont {D.~S.}\ \bibnamefont {Petrov}},\ }\bibfield  {title} {\bibinfo {title} {{Quantum Mechanical Stabilization of a Collapsing Bose-Bose Mixture}},\ }\href {https://doi.org/10.1103/PhysRevLett.115.155302} {\bibfield  {journal} {\bibinfo  {journal} {Phys. Rev. Lett.}\ }\textbf {\bibinfo {volume} {115}},\ \bibinfo {pages} {155302} (\bibinfo {year} {2015})}\BibitemShut {NoStop}%
\bibitem [{\citenamefont {Sowiński}\ and\ \citenamefont {Ángel García-March}(2019)}]{Miguelreview}%
  \BibitemOpen
  \bibfield  {author} {\bibinfo {author} {\bibfnamefont {T.}~\bibnamefont {Sowiński}}\ and\ \bibinfo {author} {\bibfnamefont {M.}~\bibnamefont {Ángel García-March}},\ }\bibfield  {title} {\bibinfo {title} {{One-dimensional mixtures of several ultracold atoms: a review}},\ }\href {https://doi.org/10.1088/1361-6633/ab3a80} {\bibfield  {journal} {\bibinfo  {journal} {Reports on Progress in Physics}\ }\textbf {\bibinfo {volume} {82}},\ \bibinfo {pages} {104401} (\bibinfo {year} {2019})}\BibitemShut {NoStop}%
\bibitem [{\citenamefont {Aksu}\ \emph {et~al.}(2021)\citenamefont {Aksu}, \citenamefont {Suba{\c{s}}{\i}},\ and\ \citenamefont {Ghazanfari}}]{aksu2021}%
  \BibitemOpen
  \bibfield  {author} {\bibinfo {author} {\bibfnamefont {S.~S.}\ \bibnamefont {Aksu}}, \bibinfo {author} {\bibfnamefont {A.~L.}\ \bibnamefont {Suba{\c{s}}{\i}}},\ and\ \bibinfo {author} {\bibfnamefont {N.}~\bibnamefont {Ghazanfari}},\ }\bibfield  {title} {\bibinfo {title} {{Phase separation in a mixture of trapped charged Bose--Einstein condensates}},\ }\href {https://iopscience.iop.org/article/10.1088/1361-6455/abd9fc/meta} {\bibfield  {journal} {\bibinfo  {journal} {Journal of Physics B: Atomic, Molecular and Optical Physics}\ }\textbf {\bibinfo {volume} {54}},\ \bibinfo {pages} {045301} (\bibinfo {year} {2021})}\BibitemShut {NoStop}%
\bibitem [{\citenamefont {Ali}\ \emph {et~al.}(2022)\citenamefont {Ali}, \citenamefont {Saif},\ and\ \citenamefont {Saito}}]{Abid}%
  \BibitemOpen
  \bibfield  {author} {\bibinfo {author} {\bibfnamefont {A.}~\bibnamefont {Ali}}, \bibinfo {author} {\bibfnamefont {F.}~\bibnamefont {Saif}},\ and\ \bibinfo {author} {\bibfnamefont {H.}~\bibnamefont {Saito}},\ }\bibfield  {title} {\bibinfo {title} {{Phase separation and multistability of a two-component Bose-Einstein condensate in an optical cavity}},\ }\href {https://doi.org/10.1103/PhysRevA.105.063318} {\bibfield  {journal} {\bibinfo  {journal} {Phys. Rev. A}\ }\textbf {\bibinfo {volume} {105}},\ \bibinfo {pages} {063318} (\bibinfo {year} {2022})}\BibitemShut {NoStop}%
\bibitem [{\citenamefont {Jiang}\ \emph {et~al.}(2024)\citenamefont {Jiang}, \citenamefont {Ji}, \citenamefont {Qin}, \citenamefont {Liu}, \citenamefont {Lu}, \citenamefont {Li},\ and\ \citenamefont {Lee}}]{Xundapra}%
  \BibitemOpen
  \bibfield  {author} {\bibinfo {author} {\bibfnamefont {X.}~\bibnamefont {Jiang}}, \bibinfo {author} {\bibfnamefont {Y.}~\bibnamefont {Ji}}, \bibinfo {author} {\bibfnamefont {X.}~\bibnamefont {Qin}}, \bibinfo {author} {\bibfnamefont {B.}~\bibnamefont {Liu}}, \bibinfo {author} {\bibfnamefont {B.}~\bibnamefont {Lu}}, \bibinfo {author} {\bibfnamefont {Y.}~\bibnamefont {Li}},\ and\ \bibinfo {author} {\bibfnamefont {C.}~\bibnamefont {Lee}},\ }\bibfield  {title} {\bibinfo {title} {{Domain formation and universally critical dynamics through phase separation in two-component Bose-Einstein condensates}},\ }\href {https://doi.org/10.1103/PhysRevA.110.063316} {\bibfield  {journal} {\bibinfo  {journal} {Phys. Rev. A}\ }\textbf {\bibinfo {volume} {110}},\ \bibinfo {pages} {063316} (\bibinfo {year} {2024})}\BibitemShut {NoStop}%
\bibitem [{\citenamefont {Sinatra}\ \emph {et~al.}(1999)\citenamefont {Sinatra}, \citenamefont {Fedichev}, \citenamefont {Castin}, \citenamefont {Dalibard},\ and\ \citenamefont {Shlyapnikov}}]{Sinatra}%
  \BibitemOpen
  \bibfield  {author} {\bibinfo {author} {\bibfnamefont {A.}~\bibnamefont {Sinatra}}, \bibinfo {author} {\bibfnamefont {P.~O.}\ \bibnamefont {Fedichev}}, \bibinfo {author} {\bibfnamefont {Y.}~\bibnamefont {Castin}}, \bibinfo {author} {\bibfnamefont {J.}~\bibnamefont {Dalibard}},\ and\ \bibinfo {author} {\bibfnamefont {G.~V.}\ \bibnamefont {Shlyapnikov}},\ }\bibfield  {title} {\bibinfo {title} {{Dynamics of Two Interacting Bose-Einstein Condensates}},\ }\href {https://doi.org/10.1103/PhysRevLett.82.251} {\bibfield  {journal} {\bibinfo  {journal} {Phys. Rev. Lett.}\ }\textbf {\bibinfo {volume} {82}},\ \bibinfo {pages} {251} (\bibinfo {year} {1999})}\BibitemShut {NoStop}%
\bibitem [{\citenamefont {Sabbatini}\ \emph {et~al.}(2011)\citenamefont {Sabbatini}, \citenamefont {Zurek},\ and\ \citenamefont {Davis}}]{Matthew}%
  \BibitemOpen
  \bibfield  {author} {\bibinfo {author} {\bibfnamefont {J.}~\bibnamefont {Sabbatini}}, \bibinfo {author} {\bibfnamefont {W.~H.}\ \bibnamefont {Zurek}},\ and\ \bibinfo {author} {\bibfnamefont {M.~J.}\ \bibnamefont {Davis}},\ }\bibfield  {title} {\bibinfo {title} {{Phase Separation and Pattern Formation in a Binary Bose-Einstein Condensate}},\ }\href {https://doi.org/10.1103/PhysRevLett.107.230402} {\bibfield  {journal} {\bibinfo  {journal} {Phys. Rev. Lett.}\ }\textbf {\bibinfo {volume} {107}},\ \bibinfo {pages} {230402} (\bibinfo {year} {2011})}\BibitemShut {NoStop}%
\bibitem [{\citenamefont {Gui}\ \emph {et~al.}(2023)\citenamefont {Gui}, \citenamefont {Zhang}, \citenamefont {Su}, \citenamefont {Lyu},\ and\ \citenamefont {Zhang}}]{Yongping}%
  \BibitemOpen
  \bibfield  {author} {\bibinfo {author} {\bibfnamefont {Z.}~\bibnamefont {Gui}}, \bibinfo {author} {\bibfnamefont {Z.}~\bibnamefont {Zhang}}, \bibinfo {author} {\bibfnamefont {J.}~\bibnamefont {Su}}, \bibinfo {author} {\bibfnamefont {H.}~\bibnamefont {Lyu}},\ and\ \bibinfo {author} {\bibfnamefont {Y.}~\bibnamefont {Zhang}},\ }\bibfield  {title} {\bibinfo {title} {{Spin-orbit-coupling-induced phase separation in trapped Bose gases}},\ }\href {https://doi.org/10.1103/PhysRevA.108.043311} {\bibfield  {journal} {\bibinfo  {journal} {Phys. Rev. A}\ }\textbf {\bibinfo {volume} {108}},\ \bibinfo {pages} {043311} (\bibinfo {year} {2023})}\BibitemShut {NoStop}%
\bibitem [{\citenamefont {Keller}\ \emph {et~al.}(2022)\citenamefont {Keller}, \citenamefont {Fogarty},\ and\ \citenamefont {Busch}}]{timkeller}%
  \BibitemOpen
  \bibfield  {author} {\bibinfo {author} {\bibfnamefont {T.}~\bibnamefont {Keller}}, \bibinfo {author} {\bibfnamefont {T.}~\bibnamefont {Fogarty}},\ and\ \bibinfo {author} {\bibfnamefont {T.}~\bibnamefont {Busch}},\ }\bibfield  {title} {\bibinfo {title} {{Self-Pinning Transition of a Tonks-Girardeau Gas in a Bose-Einstein Condensate}},\ }\href {https://doi.org/10.1103/PhysRevLett.128.053401} {\bibfield  {journal} {\bibinfo  {journal} {Phys. Rev. Lett.}\ }\textbf {\bibinfo {volume} {128}},\ \bibinfo {pages} {053401} (\bibinfo {year} {2022})}\BibitemShut {NoStop}%
\bibitem [{\citenamefont {He}\ \emph {et~al.}(2026)\citenamefont {He}, \citenamefont {Yi},\ and\ \citenamefont {Busch}}]{qd_wenbin}%
  \BibitemOpen
  \bibfield  {author} {\bibinfo {author} {\bibfnamefont {W.-B.}\ \bibnamefont {He}}, \bibinfo {author} {\bibfnamefont {S.}~\bibnamefont {Yi}},\ and\ \bibinfo {author} {\bibfnamefont {T.}~\bibnamefont {Busch}},\ }\bibfield  {title} {\bibinfo {title} {{Quantum droplets in one-dimensional mixtures of quasi--Bose-Einstein condensates and Tonks-Girardeau gases}},\ }\href {https://doi.org/10.1103/f6p4-p6b9} {\bibfield  {journal} {\bibinfo  {journal} {Phys. Rev. A}\ }\textbf {\bibinfo {volume} {114}},\ \bibinfo {pages} {023327} (\bibinfo {year} {2026})}\BibitemShut {NoStop}%
\bibitem [{\citenamefont {Bloch}\ \emph {et~al.}(2008)\citenamefont {Bloch}, \citenamefont {Dalibard},\ and\ \citenamefont {Zwerger}}]{Bloch}%
  \BibitemOpen
  \bibfield  {author} {\bibinfo {author} {\bibfnamefont {I.}~\bibnamefont {Bloch}}, \bibinfo {author} {\bibfnamefont {J.}~\bibnamefont {Dalibard}},\ and\ \bibinfo {author} {\bibfnamefont {W.}~\bibnamefont {Zwerger}},\ }\bibfield  {title} {\bibinfo {title} {{Many-body physics with ultracold gases}},\ }\href {https://doi.org/10.1103/RevModPhys.80.885} {\bibfield  {journal} {\bibinfo  {journal} {Rev. Mod. Phys.}\ }\textbf {\bibinfo {volume} {80}},\ \bibinfo {pages} {885} (\bibinfo {year} {2008})}\BibitemShut {NoStop}%
\bibitem [{\citenamefont {Chin}\ \emph {et~al.}(2010)\citenamefont {Chin}, \citenamefont {Grimm}, \citenamefont {Julienne},\ and\ \citenamefont {Tiesinga}}]{feshbach}%
  \BibitemOpen
  \bibfield  {author} {\bibinfo {author} {\bibfnamefont {C.}~\bibnamefont {Chin}}, \bibinfo {author} {\bibfnamefont {R.}~\bibnamefont {Grimm}}, \bibinfo {author} {\bibfnamefont {P.}~\bibnamefont {Julienne}},\ and\ \bibinfo {author} {\bibfnamefont {E.}~\bibnamefont {Tiesinga}},\ }\bibfield  {title} {\bibinfo {title} {{Feshbach resonances in ultracold gases}},\ }\href {https://doi.org/10.1103/RevModPhys.82.1225} {\bibfield  {journal} {\bibinfo  {journal} {Rev. Mod. Phys.}\ }\textbf {\bibinfo {volume} {82}},\ \bibinfo {pages} {1225} (\bibinfo {year} {2010})}\BibitemShut {NoStop}%
\bibitem [{\citenamefont {Girardeau}(1960)}]{Girardeau}%
  \BibitemOpen
  \bibfield  {author} {\bibinfo {author} {\bibfnamefont {M.}~\bibnamefont {Girardeau}},\ }\bibfield  {title} {\bibinfo {title} {{Relationship between Systems of Impenetrable Bosons and Fermions in One Dimension}},\ }\href {https://doi.org/10.1063/1.1703687} {\bibfield  {journal} {\bibinfo  {journal} {Journal of Mathematical Physics}\ }\textbf {\bibinfo {volume} {1}},\ \bibinfo {pages} {516} (\bibinfo {year} {1960})}\BibitemShut {NoStop}%
\bibitem [{\citenamefont {Imambekov}\ and\ \citenamefont {Demler}(2006{\natexlab{a}})}]{Imambekov}%
  \BibitemOpen
  \bibfield  {author} {\bibinfo {author} {\bibfnamefont {A.}~\bibnamefont {Imambekov}}\ and\ \bibinfo {author} {\bibfnamefont {E.}~\bibnamefont {Demler}},\ }\bibfield  {title} {\bibinfo {title} {{Exactly solvable case of a one-dimensional Bose--Fermi mixture}},\ }\href {https://doi.org/10.1103/PhysRevA.73.021602} {\bibfield  {journal} {\bibinfo  {journal} {Phys. Rev. A}\ }\textbf {\bibinfo {volume} {73}},\ \bibinfo {pages} {021602} (\bibinfo {year} {2006}{\natexlab{a}})}\BibitemShut {NoStop}%
\bibitem [{\citenamefont {Decamp}\ \emph {et~al.}(2017)\citenamefont {Decamp}, \citenamefont {Jünemann}, \citenamefont {Albert}, \citenamefont {Rizzi}, \citenamefont {Minguzzi},\ and\ \citenamefont {Vignolo}}]{Decamp_2017}%
  \BibitemOpen
  \bibfield  {author} {\bibinfo {author} {\bibfnamefont {J.}~\bibnamefont {Decamp}}, \bibinfo {author} {\bibfnamefont {J.}~\bibnamefont {Jünemann}}, \bibinfo {author} {\bibfnamefont {M.}~\bibnamefont {Albert}}, \bibinfo {author} {\bibfnamefont {M.}~\bibnamefont {Rizzi}}, \bibinfo {author} {\bibfnamefont {A.}~\bibnamefont {Minguzzi}},\ and\ \bibinfo {author} {\bibfnamefont {P.}~\bibnamefont {Vignolo}},\ }\bibfield  {title} {\bibinfo {title} {{Strongly correlated one-dimensional Bose–Fermi quantum mixtures: symmetry and correlations}},\ }\href {https://doi.org/10.1088/1367-2630/aa94ef} {\bibfield  {journal} {\bibinfo  {journal} {New Journal of Physics}\ }\textbf {\bibinfo {volume} {19}},\ \bibinfo {pages} {125001} (\bibinfo {year} {2017})}\BibitemShut {NoStop}%
\bibitem [{\citenamefont {Siegl}\ \emph {et~al.}(2018)\citenamefont {Siegl}, \citenamefont {Mistakidis},\ and\ \citenamefont {Schmelcher}}]{Siegl}%
  \BibitemOpen
  \bibfield  {author} {\bibinfo {author} {\bibfnamefont {P.}~\bibnamefont {Siegl}}, \bibinfo {author} {\bibfnamefont {S.~I.}\ \bibnamefont {Mistakidis}},\ and\ \bibinfo {author} {\bibfnamefont {P.}~\bibnamefont {Schmelcher}},\ }\bibfield  {title} {\bibinfo {title} {{Many-body expansion dynamics of a Bose-Fermi mixture confined in an optical lattice}},\ }\href {https://doi.org/10.1103/PhysRevA.97.053626} {\bibfield  {journal} {\bibinfo  {journal} {Phys. Rev. A}\ }\textbf {\bibinfo {volume} {97}},\ \bibinfo {pages} {053626} (\bibinfo {year} {2018})}\BibitemShut {NoStop}%
\bibitem [{\citenamefont {Parajuli}\ \emph {et~al.}(2023)\citenamefont {Parajuli}, \citenamefont {P{\k{e}}cak},\ and\ \citenamefont {Chien}}]{Bishal}%
  \BibitemOpen
  \bibfield  {author} {\bibinfo {author} {\bibfnamefont {B.}~\bibnamefont {Parajuli}}, \bibinfo {author} {\bibfnamefont {D.}~\bibnamefont {P{\k{e}}cak}},\ and\ \bibinfo {author} {\bibfnamefont {C.-C.}\ \bibnamefont {Chien}},\ }\bibfield  {title} {\bibinfo {title} {{Atomic boson-fermion mixtures in one-dimensional box potentials: Few-body and mean-field many-body analyses}},\ }\href {https://doi.org/10.1103/PhysRevA.107.023308} {\bibfield  {journal} {\bibinfo  {journal} {Phys. Rev. A}\ }\textbf {\bibinfo {volume} {107}},\ \bibinfo {pages} {023308} (\bibinfo {year} {2023})}\BibitemShut {NoStop}%
\bibitem [{\citenamefont {Das}(2003)}]{Kunal}%
  \BibitemOpen
  \bibfield  {author} {\bibinfo {author} {\bibfnamefont {K.~K.}\ \bibnamefont {Das}},\ }\bibfield  {title} {\bibinfo {title} {{Bose-Fermi Mixtures in One Dimension}},\ }\href {https://doi.org/10.1103/PhysRevLett.90.170403} {\bibfield  {journal} {\bibinfo  {journal} {Phys. Rev. Lett.}\ }\textbf {\bibinfo {volume} {90}},\ \bibinfo {pages} {170403} (\bibinfo {year} {2003})}\BibitemShut {NoStop}%
\bibitem [{\citenamefont {Imambekov}\ and\ \citenamefont {Demler}(2006{\natexlab{b}})}]{imambekov_exact}%
  \BibitemOpen
  \bibfield  {author} {\bibinfo {author} {\bibfnamefont {A.}~\bibnamefont {Imambekov}}\ and\ \bibinfo {author} {\bibfnamefont {E.}~\bibnamefont {Demler}},\ }\bibfield  {title} {\bibinfo {title} {{Applications of exact solution for strongly interacting one-dimensional Bose--Fermi mixture: Low-temperature correlation functions, density profiles, and collective modes}},\ }\href {https://www.sciencedirect.com/science/article/pii/S000349160500268X} {\bibfield  {journal} {\bibinfo  {journal} {Annals of Physics}\ }\textbf {\bibinfo {volume} {321}},\ \bibinfo {pages} {2390} (\bibinfo {year} {2006}{\natexlab{b}})}\BibitemShut {NoStop}%
\bibitem [{\citenamefont {Rakshit}\ \emph {et~al.}(2019)\citenamefont {Rakshit}, \citenamefont {Karpiuk}, \citenamefont {Brewczyk},\ and\ \citenamefont {Gajda}}]{Rakshit}%
  \BibitemOpen
  \bibfield  {author} {\bibinfo {author} {\bibfnamefont {D.}~\bibnamefont {Rakshit}}, \bibinfo {author} {\bibfnamefont {T.}~\bibnamefont {Karpiuk}}, \bibinfo {author} {\bibfnamefont {M.}~\bibnamefont {Brewczyk}},\ and\ \bibinfo {author} {\bibfnamefont {M.}~\bibnamefont {Gajda}},\ }\bibfield  {title} {\bibinfo {title} {{Quantum Bose-Fermi droplets}},\ }\href {https://doi.org/10.21468/SciPostPhys.6.6.079} {\bibfield  {journal} {\bibinfo  {journal} {SciPost Phys.}\ }\textbf {\bibinfo {volume} {6}},\ \bibinfo {pages} {079} (\bibinfo {year} {2019})}\BibitemShut {NoStop}%
\bibitem [{\citenamefont {Shen}\ \emph {et~al.}(2024)\citenamefont {Shen}, \citenamefont {Davidson}, \citenamefont {Bruun}, \citenamefont {Sun},\ and\ \citenamefont {Wu}}]{Wuzg}%
  \BibitemOpen
  \bibfield  {author} {\bibinfo {author} {\bibfnamefont {X.}~\bibnamefont {Shen}}, \bibinfo {author} {\bibfnamefont {N.}~\bibnamefont {Davidson}}, \bibinfo {author} {\bibfnamefont {G.~M.}\ \bibnamefont {Bruun}}, \bibinfo {author} {\bibfnamefont {M.}~\bibnamefont {Sun}},\ and\ \bibinfo {author} {\bibfnamefont {Z.}~\bibnamefont {Wu}},\ }\bibfield  {title} {\bibinfo {title} {{Strongly Interacting Bose-Fermi Mixtures: Mediated Interaction, Phase Diagram, and Sound Propagation}},\ }\href {https://doi.org/10.1103/PhysRevLett.132.033401} {\bibfield  {journal} {\bibinfo  {journal} {Phys. Rev. Lett.}\ }\textbf {\bibinfo {volume} {132}},\ \bibinfo {pages} {033401} (\bibinfo {year} {2024})}\BibitemShut {NoStop}%
\bibitem [{\citenamefont {Jiang}\ \emph {et~al.}(2019)\citenamefont {Jiang}, \citenamefont {Wu}, \citenamefont {Ye},\ and\ \citenamefont {Lee}}]{Xunda}%
  \BibitemOpen
  \bibfield  {author} {\bibinfo {author} {\bibfnamefont {X.}~\bibnamefont {Jiang}}, \bibinfo {author} {\bibfnamefont {S.}~\bibnamefont {Wu}}, \bibinfo {author} {\bibfnamefont {Q.}~\bibnamefont {Ye}},\ and\ \bibinfo {author} {\bibfnamefont {C.}~\bibnamefont {Lee}},\ }\bibfield  {title} {\bibinfo {title} {{Universality of miscible--immiscible phase separation dynamics in two-component Bose--Einstein condensates}},\ }\href {https://iopscience.iop.org/article/10.1088/1367-2630/ab00bf} {\bibfield  {journal} {\bibinfo  {journal} {New Journal of Physics}\ }\textbf {\bibinfo {volume} {21}},\ \bibinfo {pages} {023014} (\bibinfo {year} {2019})}\BibitemShut {NoStop}%
\bibitem [{\citenamefont {Filatrella}\ and\ \citenamefont {Malomed}(2016)}]{Filatrella}%
  \BibitemOpen
  \bibfield  {author} {\bibinfo {author} {\bibfnamefont {G.}~\bibnamefont {Filatrella}}\ and\ \bibinfo {author} {\bibfnamefont {B.~A.}\ \bibnamefont {Malomed}},\ }\bibfield  {title} {\bibinfo {title} {{Interfaces between Bose--Einstein and Tonks--Girardeau atomic gases}},\ }\href {https://iopscience.iop.org/article/10.1088/1367-2630/18/2/025005/meta} {\bibfield  {journal} {\bibinfo  {journal} {New Journal of Physics}\ }\textbf {\bibinfo {volume} {18}},\ \bibinfo {pages} {025005} (\bibinfo {year} {2016})}\BibitemShut {NoStop}%
\bibitem [{\citenamefont {Wang}\ \emph {et~al.}(2023)\citenamefont {Wang}, \citenamefont {Shao}, \citenamefont {Sun},\ and\ \citenamefont {Li}}]{Wangliang}%
  \BibitemOpen
  \bibfield  {author} {\bibinfo {author} {\bibfnamefont {L.-L.}\ \bibnamefont {Wang}}, \bibinfo {author} {\bibfnamefont {W.}~\bibnamefont {Shao}}, \bibinfo {author} {\bibfnamefont {Q.}~\bibnamefont {Sun}},\ and\ \bibinfo {author} {\bibfnamefont {J.}~\bibnamefont {Li}},\ }\bibfield  {title} {\bibinfo {title} {{Superfluid Bose-Fermi mixture with spin-orbit coupling}},\ }\href {https://doi.org/10.1103/PhysRevA.107.033326} {\bibfield  {journal} {\bibinfo  {journal} {Phys. Rev. A}\ }\textbf {\bibinfo {volume} {107}},\ \bibinfo {pages} {033326} (\bibinfo {year} {2023})}\BibitemShut {NoStop}%
\bibitem [{\citenamefont {Englezos}\ \emph {et~al.}(2025)\citenamefont {Englezos}, \citenamefont {Schmelcher},\ and\ \citenamefont {I.~Mistakidis}}]{Mistakidis}%
  \BibitemOpen
  \bibfield  {author} {\bibinfo {author} {\bibfnamefont {I.}~\bibnamefont {Englezos}}, \bibinfo {author} {\bibfnamefont {P.}~\bibnamefont {Schmelcher}},\ and\ \bibinfo {author} {\bibfnamefont {S.}~\bibnamefont {I.~Mistakidis}},\ }\bibfield  {title} {\bibinfo {title} {{Multicomponent one-dimensional quantum droplets across the mean-field stability regime}},\ }\href {https://doi.org/10.21468/scipostphys.19.5.133} {\bibfield  {journal} {\bibinfo  {journal} {SciPost Phys.}\ }\textbf {\bibinfo {volume} {19}},\ \bibinfo {pages} {133} (\bibinfo {year} {2025})}\BibitemShut {NoStop}%
\bibitem [{\citenamefont {Lous}\ \emph {et~al.}(2018)\citenamefont {Lous}, \citenamefont {Fritsche}, \citenamefont {Jag}, \citenamefont {Lehmann}, \citenamefont {Kirilov}, \citenamefont {Huang},\ and\ \citenamefont {Grimm}}]{Rianne}%
  \BibitemOpen
  \bibfield  {author} {\bibinfo {author} {\bibfnamefont {R.~S.}\ \bibnamefont {Lous}}, \bibinfo {author} {\bibfnamefont {I.}~\bibnamefont {Fritsche}}, \bibinfo {author} {\bibfnamefont {M.}~\bibnamefont {Jag}}, \bibinfo {author} {\bibfnamefont {F.}~\bibnamefont {Lehmann}}, \bibinfo {author} {\bibfnamefont {E.}~\bibnamefont {Kirilov}}, \bibinfo {author} {\bibfnamefont {B.}~\bibnamefont {Huang}},\ and\ \bibinfo {author} {\bibfnamefont {R.}~\bibnamefont {Grimm}},\ }\bibfield  {title} {\bibinfo {title} {{Probing the Interface of a Phase-Separated State in a Repulsive Bose-Fermi Mixture}},\ }\href {https://doi.org/10.1103/PhysRevLett.120.243403} {\bibfield  {journal} {\bibinfo  {journal} {Phys. Rev. Lett.}\ }\textbf {\bibinfo {volume} {120}},\ \bibinfo {pages} {243403} (\bibinfo {year} {2018})}\BibitemShut {NoStop}%
\bibitem [{\citenamefont {Adhikari}\ and\ \citenamefont {Salasnich}(2007)}]{Salasnich}%
  \BibitemOpen
  \bibfield  {author} {\bibinfo {author} {\bibfnamefont {S.~K.}\ \bibnamefont {Adhikari}}\ and\ \bibinfo {author} {\bibfnamefont {L.}~\bibnamefont {Salasnich}},\ }\bibfield  {title} {\bibinfo {title} {{One-dimensional superfluid Bose-Fermi mixture: Mixing, demixing, and bright solitons}},\ }\href {https://doi.org/10.1103/PhysRevA.76.023612} {\bibfield  {journal} {\bibinfo  {journal} {Phys. Rev. A}\ }\textbf {\bibinfo {volume} {76}},\ \bibinfo {pages} {023612} (\bibinfo {year} {2007})}\BibitemShut {NoStop}%
\bibitem [{\citenamefont {Goldenfeld}(1992)}]{Goldenfeld}%
  \BibitemOpen
  \bibfield  {author} {\bibinfo {author} {\bibfnamefont {N.~D.}\ \bibnamefont {Goldenfeld}},\ }\href@noop {} {\emph {\bibinfo {title} {Lectures On Phase Transitions And The Renormalization Group}}}\ (\bibinfo  {publisher} {Westview Press},\ \bibinfo {year} {1992})\BibitemShut {NoStop}%
\bibitem [{\citenamefont {Keller}\ \emph {et~al.}(2023)\citenamefont {Keller}, \citenamefont {Fogarty},\ and\ \citenamefont {Busch}}]{tim_scipost}%
  \BibitemOpen
  \bibfield  {author} {\bibinfo {author} {\bibfnamefont {T.}~\bibnamefont {Keller}}, \bibinfo {author} {\bibfnamefont {T.}~\bibnamefont {Fogarty}},\ and\ \bibinfo {author} {\bibfnamefont {T.}~\bibnamefont {Busch}},\ }\bibfield  {title} {\bibinfo {title} {{Fermionization of a few-body Bose system immersed into a Bose-Einstein condensate}},\ }\href {https://doi.org/10.21468/SciPostPhys.15.3.095} {\bibfield  {journal} {\bibinfo  {journal} {SciPost Phys.}\ }\textbf {\bibinfo {volume} {15}},\ \bibinfo {pages} {095} (\bibinfo {year} {2023})}\BibitemShut {NoStop}%
\bibitem [{\citenamefont {Ferioli}\ \emph {et~al.}(2019)\citenamefont {Ferioli}, \citenamefont {Semeghini}, \citenamefont {Masi}, \citenamefont {Giusti}, \citenamefont {Modugno}, \citenamefont {Inguscio}, \citenamefont {Gallem\'{\i}}, \citenamefont {Recati},\ and\ \citenamefont {Fattori}}]{exp_Ferioli}%
  \BibitemOpen
  \bibfield  {author} {\bibinfo {author} {\bibfnamefont {G.}~\bibnamefont {Ferioli}}, \bibinfo {author} {\bibfnamefont {G.}~\bibnamefont {Semeghini}}, \bibinfo {author} {\bibfnamefont {L.}~\bibnamefont {Masi}}, \bibinfo {author} {\bibfnamefont {G.}~\bibnamefont {Giusti}}, \bibinfo {author} {\bibfnamefont {G.}~\bibnamefont {Modugno}}, \bibinfo {author} {\bibfnamefont {M.}~\bibnamefont {Inguscio}}, \bibinfo {author} {\bibfnamefont {A.}~\bibnamefont {Gallem\'{\i}}}, \bibinfo {author} {\bibfnamefont {A.}~\bibnamefont {Recati}},\ and\ \bibinfo {author} {\bibfnamefont {M.}~\bibnamefont {Fattori}},\ }\bibfield  {title} {\bibinfo {title} {{Collisions of Self-Bound Quantum Droplets}},\ }\href {https://doi.org/10.1103/PhysRevLett.122.090401} {\bibfield  {journal} {\bibinfo  {journal} {Phys. Rev. Lett.}\ }\textbf {\bibinfo {volume} {122}},\ \bibinfo {pages} {090401} (\bibinfo {year} {2019})}\BibitemShut {NoStop}%
\end{thebibliography}%

\begin{widetext}

\begin{center}
    \textbf{Supplementary Material}
\end{center} 

This Supplemental Material provides additional results supporting the main text, including the ground-state energy of a TG gas confined in a box, the derivation of the equations of motion for the mixture, details of the mean-field analysis, and additional density profiles for different system parameters.

\section{The Tonks–Girardeau gas}

The ground-state energy of a TG gas consisting of $N$ particles confined to a box of length $L$ is
\begin{equation}
E_{\text{TG}}=
\sum_{n=1}^{N}\frac{\pi^2n^2}{2L^2}
=
\frac{\pi^2N(N+1)(2N+1)}{12L^2},
\end{equation}
where we have used Faulhaber's formula,
$\sum_{n=1}^{N}n^2=N(N+1)(2N+1)/6$. In the large-$N$ limit, \(N\gg1\), the leading contribution to the ground-state energy is
\begin{equation}
E_{\text{TG}}
\simeq
\frac{\pi^2N^3}{6L^2}.
\end{equation}

\section{Equations of motion}

The energy functional of the BEC–TG mixture is given by
\begin{equation}
E=
\int dx\,\left[
\psi^{*}(x)
\left(
-\frac{1}{2}\frac{\partial^2}{\partial x^2}
+\frac{1}{2}g_{\text{BEC}}|\psi(x)|^2
\right)
\psi(x)
+\sum_{n=1}^{N}
\phi_n^{*}(x)
\left(
-\frac{1}{2}\frac{\partial^2}{\partial x^2}
\right)
\phi_n(x)
+g_{\text{int}}|\psi(x)|^2\rho(x)
\right].
\label{eq_E}
\end{equation}
The BEC wave function $\psi(x)$ and the TG orbitals $\{\phi_n(x)\}$ satisfy the normalization conditions
\begin{equation}
\int dx\,|\psi(x)|^2=N_{\text{BEC}},
\qquad
\int dx\,|\phi_n(x)|^2=1.
\end{equation}
To minimize the energy subject to these constraints, we introduce the Lagrange functional
\begin{equation}
\mathcal{L}=E-\mu\left(\int dx\,|\psi(x)|^2-N_{\text{BEC}}\right)
-\sum_n\epsilon_n
\left(\int dx\,|\phi_n(x)|^2-1\right),
\end{equation}
where \(\mu\) and \(\epsilon_n\) are Lagrange multipliers. The stationary conditions are
\begin{equation}
\frac{\delta \mathcal{L}}{\delta\psi^{*}(x)}=0,
\qquad
\frac{\delta \mathcal{L}}{\delta\phi_n^{*}(x)}=0.
\end{equation}
These conditions yield the coupled equations of motion
\begin{eqnarray}
\left[
-\frac{1}{2}\frac{\partial^2}{\partial x^2}
+g_{\text{int}}\rho(x)
+g_{\text{BEC}}|\psi(x)|^2
\right]\psi(x)
&=&
\mu\psi(x),
\label{eq_mix_bec}
\\
\left[
-\frac{1}{2}\frac{\partial^2}{\partial x^2}
+g_{\text{int}}|\psi(x)|^2
\right]\phi_n(x)
&=&
\epsilon_n\phi_n(x).
\label{eq_mix_tg}
\end{eqnarray}

Figure~\ref{tgbec_Nall} shows the density distributions of the BEC and TG gas as functions of the interspecies repulsion for $N=50,60,70,80$ and $90$, with the density held fixed. The results are nearly identical for all system sizes. After an appropriate rescaling, the density profiles near the miscible–immiscible transition exhibit scale invariance and self-similarity~\cite{Goldenfeld}. These results provide strong evidence that the phase-separation transition persists in the thermodynamic limit.

\begin{figure*}[tb]
\centering
\includegraphics[width=.8\linewidth]
{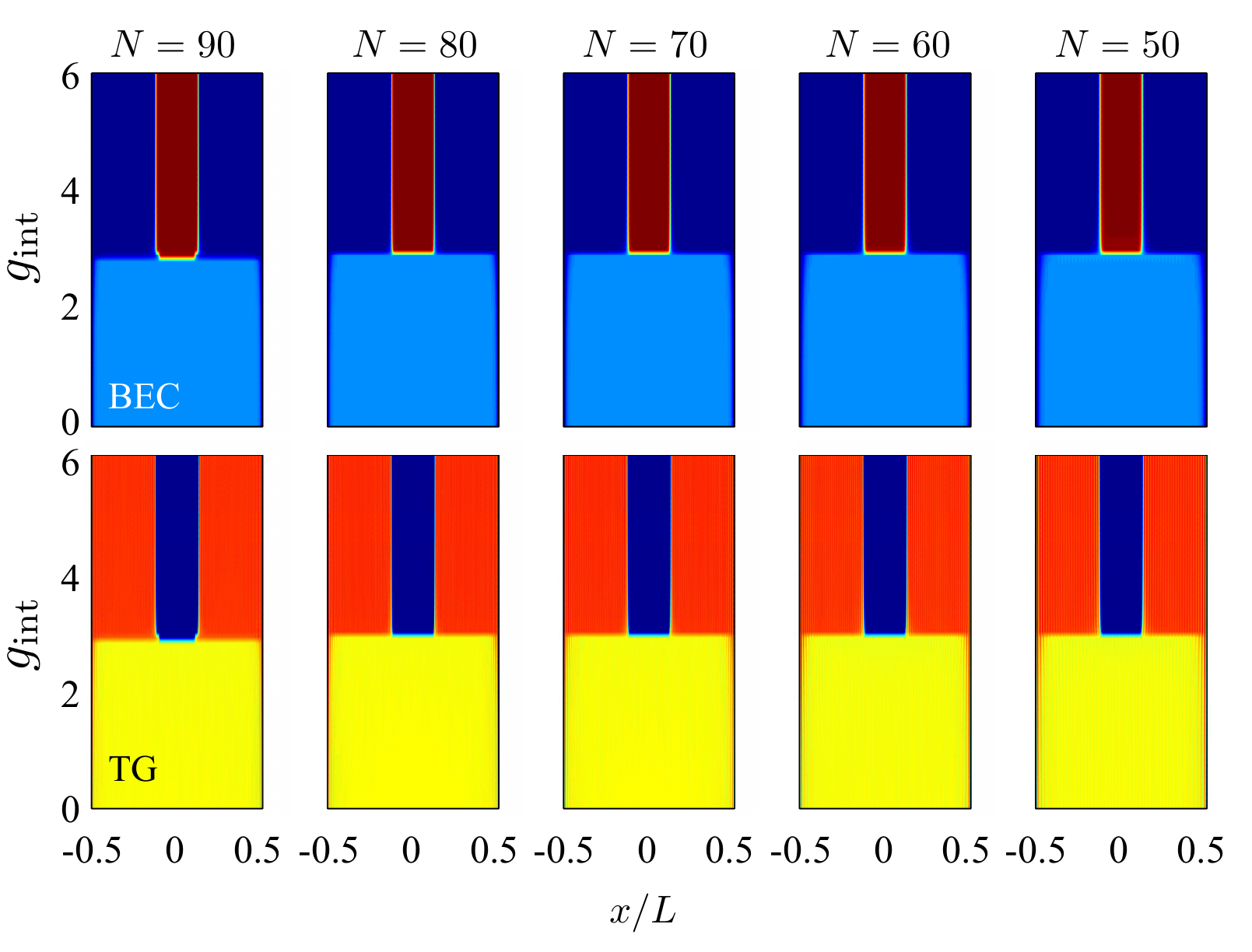}
\caption{Normalized density distributions of the BEC (upper panels) and TG gas (lower panels) for different particle numbers. The parameters are $L=N_{\text{TG}}=N_{\text{BEC}}=N$ and $g_{\text{BEC}}=1$.} 
\label{tgbec_Nall}
\end{figure*}


\section{Mean-field analysis}
To analyze the model within the mean-field approximation,  we assume that both components are uniformly distributed in the miscible phase with coupling $g_{\text{BEC}}$ and $g_{\text{int}}$, the ground-state energy before phase separation is
\begin{equation}
E_0=
\frac{g_{\text{BEC}}N_{\text{BEC}}^2}{2L}
+\frac{\pi^2N_{\text{TG}}^3}{6L^2}
+g_{\text{int}}\frac{N_{\text{BEC}}N_{\text{TG}}}{L}.
\end{equation}
We introduce the energy density $\epsilon=E_0/L$, which is purely a function of the component densities $n_{\text{BEC}}=N_{\text{BEC}}/L$ and $n_{\text{TG}}=N_{\text{TG}}/L$. The uniform mixture is stable when the Hessian matrix of the energy density is positive definite. For repulsive intraspecies interactions, this requires
\begin{equation}
D(n_{\text{BEC}},n_{\text{TG}})=
\det\left[
\frac{\partial^2\epsilon}
{\partial n_i\,\partial n_j}
\right]
>0,
\end{equation}
where $i,j\in\{BEC,TG\}$. Evaluating the determinant gives
\begin{equation}
D(n_{\text{BEC}},n_{\text{TG}})=
\begin{vmatrix}
g_{\text{BEC}} & g_{\text{int}}\\
g_{\text{int}} & \pi^2n_{\text{TG}}
\end{vmatrix}
=\pi^2 g_{\text{BEC}} n_{\text{TG}}-g_{\text{int}}^2.
\end{equation}
The miscible phase is therefore stable when
\begin{equation}
g_{\text{int}}<\pi\sqrt{g_{\text{BEC}} n_{\text{TG}}}.
\end{equation}
When this condition is violated, the uniform mixture becomes unstable toward phase separation.

After phase separation, the two components occupy distinct spatial regions of lengths $L_{\text{BEC}}$ and $L_{\text{TG}}$, where $L_{\text{BEC}}+L_{\text{TG}}=L$. Since their density overlap vanishes, the interspecies interaction does not contribute to the ground-state energy. Within the mean-field approximation, the energy is therefore
\begin{equation}
E_0=\frac{g_{\text{BEC}}N_{\text{BEC}}^2}{2L_{\text{BEC}}}+\frac{\pi^2N_{\text{TG}}^3}{6L_{\text{TG}}^2}.
\end{equation}
The equilibrium values of $L_{\text{BEC}}$ and $L_{\text{TG}}$ are obtained by minimizing $E_0$ subject to the constraint $L_{\text{TG}}=L-L_{\text{BEC}}$. The corresponding stationary condition is
\begin{equation}
\frac{\partial E_0}{\partial L_{\text{BEC}}}
=-\frac{g_{\text{BEC}}N_{\text{BEC}}^2}{2L_{\text{BEC}}^2}
+\frac{\pi^2N_{\text{TG}}^3}{3L_{\text{TG}}^3}
= 0.
\end{equation}
After some algebra, this condition reduces to the cubic equation
\begin{equation}
\nu^3-g^{\prime}\nu-g^{\prime}=0,
\end{equation}
where
\begin{equation}
\nu=\frac{L}{L_{\text{BEC}}}-1
=\frac{L_{\text{TG}}}{L_{\text{BEC}}},
\qquad
g^{\prime}=\frac{2\pi^2N_{\text{TG}}^3}{3g_{\text{BEC}}N_{\text{BEC}}^2L}
>0.
\end{equation}
This equation determines the relative spatial extent of the two components in the phase-separated regime. It has a single positive root, while the remaining two roots are either both negative or form a complex-conjugate pair, as shown in Fig.~\ref{MF_nu_root}. Only the positive root is physically admissible. Once $\nu$ is determined, the length occupied by the BEC is
\begin{equation}
L_{\text{BEC}}=\frac{L}{1+\nu}.
\end{equation}

\begin{figure}[tb]
\centering
\subfigure{ \includegraphics[width=0.6\linewidth]
{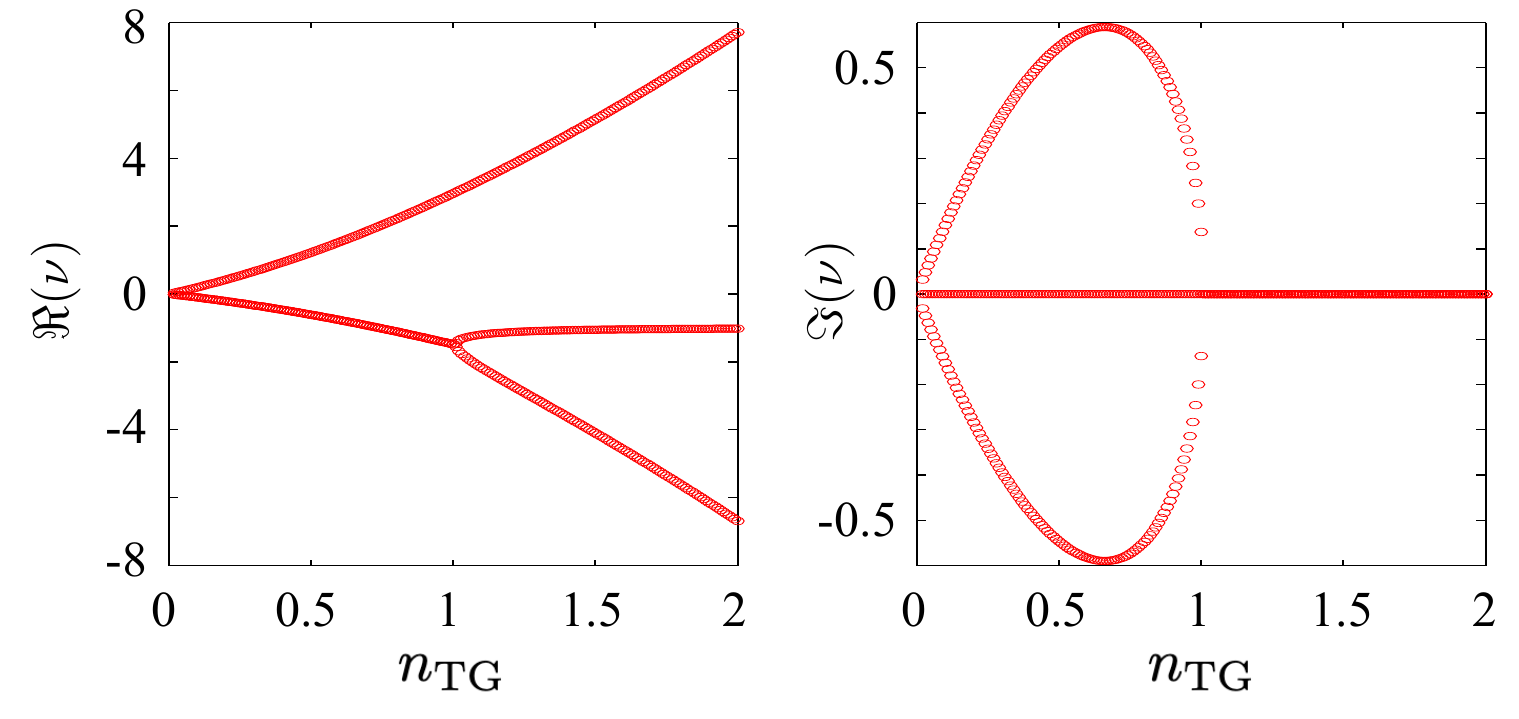}}
\caption{Roots of the mean-field equation for $g_{\text{BEC}}=1$ and $n_{\text{BEC}}=1$.} 
\label{MF_nu_root}
\end{figure}

Table~\ref{Lbec} lists the solutions and corresponding BEC occupation lengths for different densities of the mixture. Figure~\ref{tgbec_gbec1_Lag} shows the mean-field prediction for the dependence of the BEC occupation length on the TG-gas density.

\begin{table*}
\centering
\caption{Mean-field predictions for \(g_{\text{BEC}}=1\).}
\begin{tabular}
{p{1.8cm}p{1.8cm}p{1.8cm}p{1.8cm}p{1.8cm}ccccc}
\hline
\hline
\(n_{\text{BEC}}\) & \(n_{\text{TG}}\) & \(g_\text{MF}^{c}\) & \(\nu\) & \(L_{\text{BEC}}/L\) \\
\hline
1  & 1   & \(\pi\)           & 2.9600 & 0.2525 \\
5  & 2.5 & \(\sqrt{2.5}\pi\) & 2.4112 & 0.2930 \\
10 & 10  & \(\sqrt{10}\pi\)  & 8.5715 & 0.1045 \\
\hline
\hline
\end{tabular}
\label{Lbec}
\end{table*}

\vspace{2em}

\begin{figure}[htbp]
\centering
\subfigure{ \includegraphics[width=0.5\linewidth]
{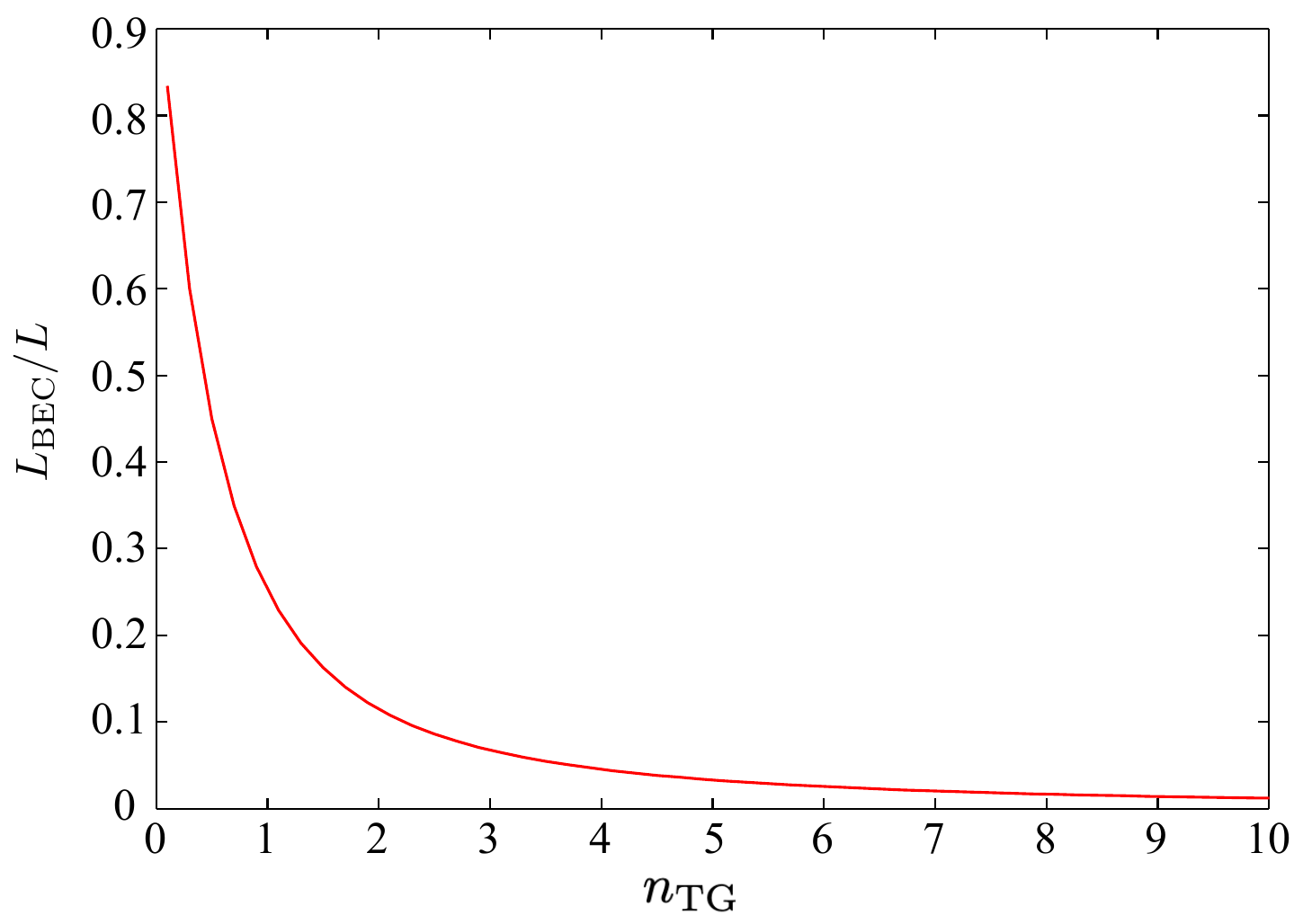}}
\caption{Mean-field prediction for the ratio of the BEC occupation length $L_{\text{BEC}}$ to the total system length $L$ as a function of the TG-gas density. } 
\label{tgbec_gbec1_Lag}
\end{figure}

\section{Order parameter in statistical physics}

At zero temperature, the Hamiltonian can be written in the form
\begin{equation}
H(\lambda)=H_0+\lambda\hat{\phi},
\end{equation}
where $\lambda$ is the parameter driving the phase transition and $\hat{\phi}$ is its conjugate observable. According to the Hellmann–Feynman theorem, the derivative of the ground-state energy $U$ with respect to $\lambda$ is
\begin{equation}
\frac{\partial U}{\partial\lambda}
=
\left\langle\frac{\partial H}{\partial\lambda}\right\rangle
=
\langle\hat{\phi}\rangle
\equiv\phi.
\end{equation}
Thus, $\phi$ describes the response of the ground-state energy to a change in the driving parameter and can be used to characterize the change in ordering across the transition.

For the BEC–TG mixture, the driving parameter is the interspecies coupling, $\lambda=g_{\text{int}}$. From the energy functional of the mixture, its conjugate quantity is
\begin{equation}
\phi=\int dx\,\rho(x)n(x),
\end{equation}
which measures the density overlap between the two components. In this work, we use the dimensionless form defined in Eq.~(\ref{op_denscov}), obtained by normalizing the density overlap to its value for uniform, fully overlapping components. As demonstrated by the phase diagram in Fig.~\ref{fig_tgbec_L10_gbec1_PD_ntg}, this normalized order parameter clearly distinguishes the miscible and phase-separated phases of the BEC–TG mixture.

\section{Influence of the initial state}

The ground states of Eqs.~(\ref{eq_mix_bec}) and~(\ref{eq_mix_tg}) are obtained through imaginary-time evolution and self-consistent numerical iteration. Because these equations are nonlinear, their numerical solutions can depend on the chosen initial state. In this section, we examine how this choice affects the calculated ground state and the identification of the phase transition.

Figures~\ref{tgbecSA_psi0rho0_E0}(a) and~\ref{tgbecSA_psi0rho0_E0}(b) show the two initial configurations considered in our calculations: (I) a symmetric state and (II) an asymmetric state. Figure~\ref{tgbecSA_psi0rho0_E0}(c) presents the corresponding ground-state energies. In the miscible regime, the two initial states generally produce nearly identical density profiles, ground-state energies, and critical interaction strengths. In the phase-separated regime, however, the asymmetric initial state can converge to a configuration containing a single interface. At $g_{\text{int}}=6$, the energy of this asymmetric configuration is approximately $0.25\%$ lower than that obtained from the symmetric initial state. Near the critical point, the asymmetric initial state may instead remain trapped in a higher-energy metastable configuration and therefore does not reproduce the first-order transition as clearly as the symmetric initial state.

For a finite system with open boundaries, the interfaces make a small contribution to the total energy, resulting in a slight difference between the solutions obtained from the symmetric and asymmetric initial states. Under periodic boundary conditions, the two initial states yield consistent results. Their differences also vanish in the thermodynamic limit, in which both initial conditions lead to the same self-consistent solution.

Figure~\ref{tgbec_NL100_EbecEtg_I&II} shows the individual contributions to the ground-state energy: the kinetic energy of the BEC, the nonlinear interaction energy within the BEC, the kinetic energy of the TG gas, and the interspecies interaction energy. Results are shown for both the symmetric initial state (circles) and the asymmetric initial state (dashed lines). The BEC kinetic energy, represented by the red curves, remains small throughout the parameter range and can therefore be neglected to a good approximation. By contrast, the TG-gas kinetic energy, represented by the cyan curves, initially decreases as the interspecies repulsion increases within the miscible phase. This behavior can be understood as an interaction-induced suppression of the TG-gas motion by the BEC component, analogous to the enhanced effective mass of a heavy polaron, which leads to a reduction in the TG-gas kinetic energy.

\begin{figure*}[tb]
\begin{center}
\includegraphics[width=.8\linewidth]
{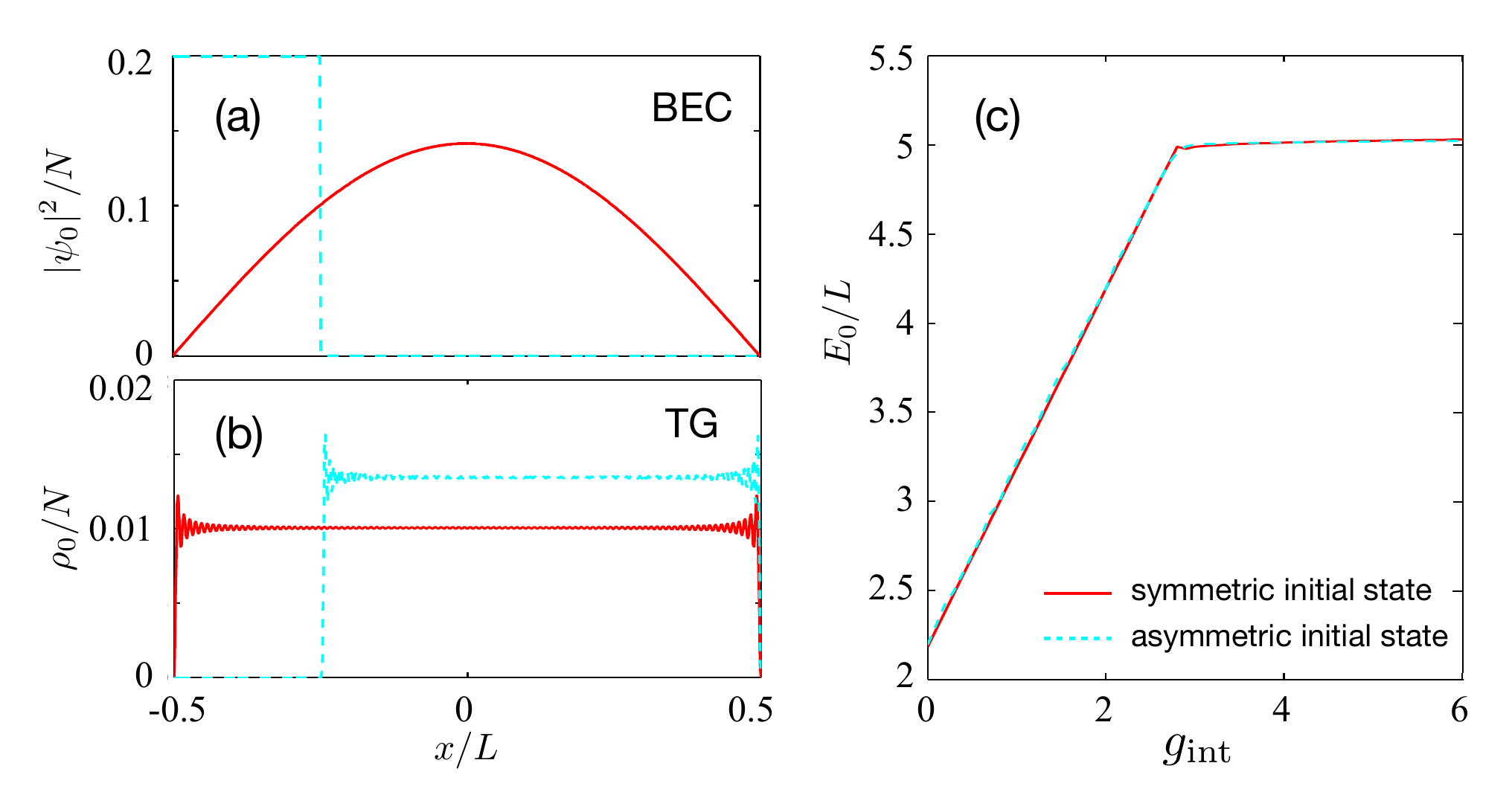}
\end{center}
\caption{(a,b) Density distributions of the BEC and TG gas for a symmetric and an asymmetric initial configurations. (c) Corresponding ground-state energies obtained from the two initial states. At $g_{\text{int}}=6$, the relative difference between the energies represented by the red and cyan curves is approximately 0.25\%.   }
\label{tgbecSA_psi0rho0_E0}
\end{figure*}

\begin{figure*}
\begin{center}
\includegraphics[scale=0.5]{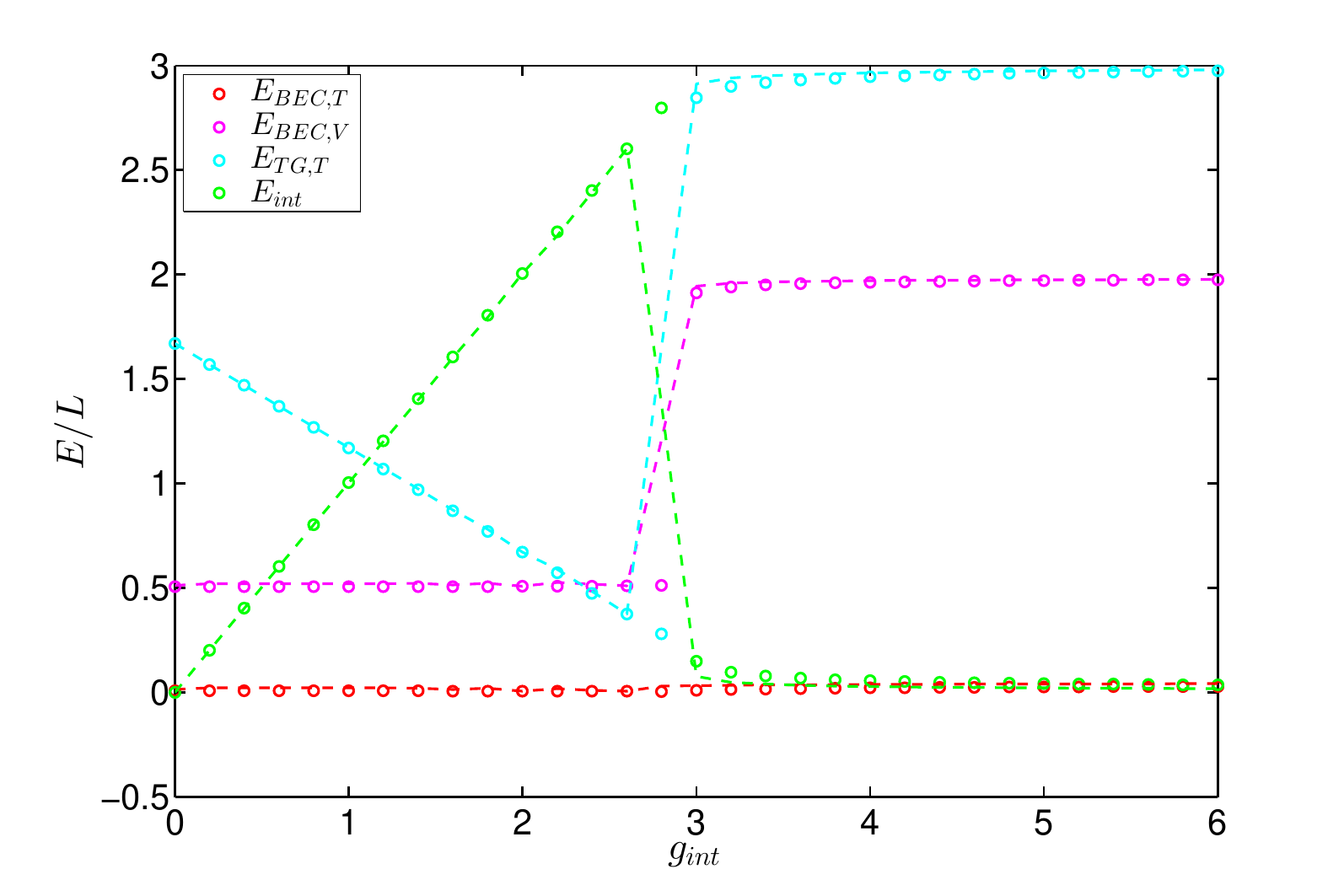}
\end{center}
\caption{The ground state energy contributions to the energy functional for the symmetric initial state (circles) and for the asymmetric initial state (dash lines).}
\label{tgbec_NL100_EbecEtg_I&II}
\end{figure*}

\end{widetext}

\end{document}